\PassOptionsToPackage{hyphens}{url}
\documentclass{aa}  

\usepackage{natbib}       
\usepackage{xcolor}
\usepackage{listings}
\usepackage{textcomp}
\usepackage{caption}
\usepackage{graphicx}
\usepackage{txfonts}
\usepackage{lipsum}
\usepackage{subcaption}     
\usepackage{lscape}       
\usepackage{placeins}       
                
\usepackage[]{hyperref}
\hypersetup{colorlinks=true,linkcolor=blue,citecolor=blue,filecolor=blue,urlcolor=blue,}

\def\gaia{\textit{Gaia}\xspace}
\def\gmag{\ensuremath{G}\xspace}
\def\gbp{\ensuremath{G_{\rm BP}}\xspace}
\def\grp{\ensuremath{G_{\rm RP}}\xspace}

\makeatletter
\DeclareRobustCommand*{\fieldName}[1]{%
  \begingroup\@fieldName\scantokens{\texttt{#1}\noexpand}\endgroup}
\begingroup\lccode`\~=`\_\relax
   \lowercase{\endgroup\def\@fieldName{\catcode`\_=\active \let~\_}}
\makeatother

\begin{document}

   \title{\textit{Gaia} Data Release 4}

   \subtitle{Supervised Classification of Variable Sources}

%
%
%

\author{
  N. Chornay
      \inst{1}\corrauth{Nick.Chornay@unige.ch}
   \and
    B. Holl
      \inst{1, 2} \email{Berry.Holl@unige.ch}
   \and
  L. Rimoldini
      \inst{1} \email{Lorenzo.Rimoldini@unige.ch}
   \and
  P. Gavras
      \inst{3} \email{panagiotis.gavras@ext.esa.int}
   \and
  P. Huijse
       \inst{4} \email{pablo.huijse@kuleuven.be}
  \and
  J. Merc
      \inst{5, 6} \email{jaroslav.merc@mff.cuni.cz}
   \and
  M. Audard
      \inst{2} \email{Marc.Audard@unige.ch}
   \and
  C. Chaudet
      \inst{1} \email{Claude.Chaudet@unige.ch}
   \and
  G. Jevardat de Fombelle
      \inst{1} \email{Gregory.Jevardat@unige.ch}
   \and
  N. Mowlavi
      \inst{2} \email{Nami.Mowlavi@unige.ch}
   \and
  K. Nienartowicz
      \inst{1,7} \email{Krzysztof.Nienartowicz@unige.ch}
   \and
  P. García-Lario
      \inst{8} \email{pedro.garcia.lario@esa.int}
   \and
  D. W. Evans
      \inst{9} \email{dwe@ast.cam.ac.uk}
   \and
  M. Riello
    \inst{9} \email{mriello@ast.cam.ac.uk}
   \and
  L. Eyer
      \inst{2} \email{Laurent.Eyer@unige.ch}
    }

   \institute{
  Department of Astronomy, University of Geneva, Chemin d'Ecogia 16, 1290 Versoix, Switzerland
\and 
  Department of Astronomy, University of Geneva, Chemin Pegasi 51, 1290 Versoix, Switzerland
\and 
  Starion for European Space Agency (ESA), Camino bajo del Castillo, s/n, Urbanización Villafranca del Castillo, Villanueva de la Cañada, 28692 Madrid, Spain
\and 
  Institute of Astronomy, KU Leuven, Celestijnenlaan 200D, B-3001 Leuven, Belgium
\and 
  Astronomical Institute of Charles University, V Hole\v{s}ovi\v{c}k{\'a}ch 2, Prague, 18000, Czech Republic
\and 
  Instituto de Astrof\'isica de Canarias, Calle Vía Láctea, s/n, E-38205 La Laguna, Tenerife, Spain
\and 
  Sednai Sàrl, Rue des Marbriers 4, 1204 Genève, Switzerland
\and 
  European Space Agency (ESA), European Space Astronomy Centre (ESAC), Camino Bajo del Castillo s/n, Urb.\ Villafranca del Castillo, 28692 Villanueva de la Cañada, Spain 
\and 
  Institute of Astronomy, University of Cambridge, Madingley Road, Cambridge CB3~0HA, United Kingdom
  }

   \date{Received - / Accepted -}

 
  \abstract
  {The time-domain nature of the \gaia mission makes its data an excellent basis for variability studies. With a doubling in both the number of observations and the observing baseline, \gaia Data Release 4 (DR4) represents a significant step forwards.}
   {We aim to provide an automated classification of photometrically variable \gaia DR4 sources.} 
   {We trained machine learning models for 48 different variability classes and subclasses and ran them on features extracted from the \gaia photometric time series, mean spectrophotometry, and astrometry for the 278~million candidate variables.
   }
   {We publish a catalogue of class scores for all candidate variable sources, including 26~million with a single best class assignment based on further filtering.}
   {}


   \maketitle
   \nolinenumbers

\section{Introduction}

Photometric variability offers astrophysical insights in areas ranging from internal stellar structure \citep{aerts2021astroseismology} to the extragalactic distance scale \citep{leavittpickering1912,branch1992sne,riess2016hubbleconstant}. The execution of large-scale photometric surveys has dramatically increased the quantity of photometric data available for such studies. The \gaia mission \citep{DR1-DPACP-18} occupied a unique vantage point, as a space-based observatory which continuously observed the entire sky for over ten years, making repeated multi-band photometric measurements alongside astrometry and spectroscopy. These data from \gaia offer a unique lens through which to identify, classify, and study variable sources.

Within the variability processing efforts of the \gaia consortium \citep{DR4-DPACP-255}, the classification of variable sources is accomplished via supervised machine learning models in order to efficiently accommodate the vast quantities of data \citep{2018arXiv181103919R,DR3-DPACP-165}; such approaches have been widely adopted in astronomy alongside the expansion of photometric surveys \citep[e.g.,][]{richards2011variablestarsrf}. Taking as input candidate variable sources, their photometric time series, and other data (Sect.~\ref{sect:data}), the module both produces the general classification that is published in the \gaia archive, and defines the input for many specific object studies (SOSs), which perform further analysis, selection, and characterisation of specific object types.

This paper presents the methods and results for the penultimate \gaia Data Release, DR4 \citep[][]{DR4-DPACP-297}. The methodology follows the typical approach to supervised machine learning: the definition of a training and validation set (Sect.~\ref{sect:training}), the computation of features (Sect.~\ref{sect:features}), model construction and assessment (Sect.~\ref{sect:models}), and execution on unseen data (Sect.~\ref{sect:results}). The results are a large catalogue of variable source candidates (Sect.~\ref{sect:output}) that offer a rich starting point for the exploration of photometric variability in \gaia data. 

\section{Data} \label{sect:data}

The \gaia data are processed iteratively, with a greater proportion of the mission data covered in each cycle. \gaia DR4 covers 66~months of data collection, nearly twice the duration of DR3 and about half of the entire mission.
Variability processing is done for the approximately 2~billion sources with at least 5 field-of-view (FoV) transit magnitudes in the \gmag band. These sources have, on average, about 60~FoV transits in total.

In addition to time series in the \gmag band, which represents an aggregate of the fitted flux values from up to nine charge-coupled devices (CCDs) and typically has the highest signal-to-noise ratio, the data processed also include time series of integrated fluxes \gbp and \grp from the blue photometer (BP) and red photometer (RP) respectively, as well as the mean spectra from those instruments.
Neither time series of spectra from the BP and RP nor the data from the Radial Velocity Spectrometer are used in this iteration of the supervised classification, but they are leveraged elsewhere in the variability processing. The photometric zero points used in the different bands were slightly different to the final ones, though such a shift has no impact in the absence of comparison with external photometric data.

Some \gaia sources are affected by issues such as crowding and blending and thus require special photometric processing. These are considered secondary (as opposed to primary) sources \citep{DR4-DPACP-281}. It was observed that the photometric time series of secondary sources are much more likely to exhibit spurious variability, so these sources were considered separately within certain stages of the variability processing, notably with separate classifiers for the General Variability Detection \citep[GVD;][]{DR4-DPACP-244} module.

Within the variability pipeline, so-called operators are used to adjust and filter the various time series, most notably by performing outlier rejection. In DR4, the approach is expanded to encompass the individual \gmag CCDs, with a modified CCD outlier rejection and merging procedure being used to recompute the \gmag FoV magnitudes \citep{DR4-DPACP-255}, thereby reducing both the scatter in the data and the empirically derived uncertainties. The nominal uncertainties of all transit magnitudes are also scaled following an empirical relation \citep{DR4-DPACP-281}.

Models were trained on training sets drawn from sources meeting the variability processing criteria, but executed only on sources identified as candidate variables by the preceding GVD module. Like the rest of the variability output, published results are limited to sources with at least five \gmag field-of-view measurements remaining \emph{after} the application of the operator chain.

\section{Training sets} \label{sect:training}

In keeping with the approach used in previous iterations of the processing, the training set consists of \gaia sources with labels taken from an extensive cross-match with literature catalogues \citep[][updated for DR4]{gavras2023xm}. In addition, a set of unlabelled, "anonymous" sources was included as an extra class in a semi-supervised fashion. 

The use of literature labels allows the model to benefit from longer time series, deeper observations, and other modalities such as spectroscopy. Compared to using simulated data, it naturally captures the range of source behaviours of different variability types without reliance on an accurate understanding of the entire data processing pipeline.

Nonetheless this approach inherits the biases and limitations of those input catalogues, most notably in sky and magnitude distributions but also more complex selection functions. Of course there is also the issue of misclassification, due to limitations of the data or methodology. For certain causes, such as period aliases or completely spurious signals, independent \gaia data are unlikely to have the same features that led to the mistaken identification, so a robust model can avoid learning the same errors. That said, \gaia data are increasingly used in literature, and indeed the \gaia catalogues from previous data releases are themselves included in the cross match and training sets, so a degree of caution is necessary.

The provenance of the training set must also be considered when assessing the model performance. The situation can be contrasted with one in which a model for a survey is trained based on human labelling of that survey's data. In such cases, one can be more certain both of the classification itself and that there is enough information to make the classification. In contrast, not all literature variable sources are actually detectable as such in \gaia data, and the \gaia data may legitimately support a different class of variability, in which case recreating literature labels is in fact undesirable.

Certain class distinctions in literature can be rather arbitrary, especially for phenomena that exist on a continuum or are difficult to distinguish without additional data. Examples include the amplitude threshold separating Miras from semi-regular long-period variables \citep{2009AcA....59..239S}, the period separation between $\delta$ Scuti and Cepheids \citep{soszynski2022ogledscuti}, and the subtypes of eclipsing binaries. In these cases the training sets reflect a (possibly contradictory) sample of labels from literature rather than some ground truth.

\subsection{Selection}

Training samples were defined for many classes in the updated cross-match catalogue. The selection was made independently for each class and subclass, including subclasses that are not published individually.
After the selection of a reliable set of literature catalogues for each type, further cuts were made at the source level based on time series statistics and other attributes not already used in the cross match process, in order to improve the purity of the sample with respect to failed cross matches and mislabelling and to ensure a degree of detectability in the \gaia data. For very small classes light curves were inspected visually. Literature references for each class are listed in Table \ref{table:training_references}.

\subsection{Anonymous sources} \label{sect:training:anon}
The set of classes coming from the cross-match catalogue is not exhaustive; that is, not every source identified as variable in \gaia data corresponds to a variability type from literature. This is partially due to limited knowledge, but also artefacts of the data collection and processing such as measurement noise and spurious signals. In fact, this latter class of objects may constitute a significantly greater source of contamination, since the types of variability absent from our cross-match are, by construction, relatively rare. In either case, if a classifier does not see these sources during training, its behaviour on them can be unpredictable \citep[the "out-of-distribution" problem;][]{datasetShiftInMachineLearning2008}.

Such sources can pollute known classes, especially those that are relatively easy to classify within the training set. High amplitude and periodic spurious variables \citep[due to noise or to scan angle effects for extended and unresolved multiple objects][]{DR3-DPACP-164} can mimic pulsators (this motivated the inclusion of galaxies as a class in \gaia DR3). Faint outliers in otherwise constant time series of bright stars may look like exoplanetary transits to a classifier that has not seen similar sources with any other label. A classifier that has not been exposed to these instances during training does not learn to distinguish them.

Effectively, most of these sources are intrinsically constant but appear variable in the \gaia data (though the ideas in this section also generalise to genuine variability of unseen types). They are not necessarily excluded by the preceding GVD module, both due to the selection and construction of its training set and to the limitations of a simpler model with fewer features. One option, adopted in \gaia DR3, is to use literature-identified constant sources as a negative class during training. However, it is difficult to assemble a sample sufficiently large and adequately representative of \gaia observations to be effective, not only due to limitations in sky and magnitude distributions but also to the particularities of the \gaia processing in crowded regions or of extended sources.

Instead, the problem can be viewed as a situation similar to spam filtering or disease diagnosis where negative labels are incomplete or fully absent. Semi-supervised learning techniques have been developed to deal with this, namely positive-unlabelled learning \citep{liu2003building, li2005pulearning}.
Under certain assumptions, conventional supervised learning methods can be used, treating the unlabelled data as a negative class \citep{elkan2008learning}. This negative class will be contaminated (i.e. contain some genuine variables), but the number of mislabelled negative instances will be tiny compared to the number of positive instances of any one class. A model that generalises well and is robust to some noise in its training labels will be minimally affected.

Thus a random sample of \gaia sources lacking literature labels was added to the training sets as an “anonymous” class, called OTHER in the published results. The former nomenclature follows that of a similarly selected class, expected to be dominated by stars, used for the \gaia Discrete Source Classifier \citep{bailerjones2021dsc}.
Separate selections were made of primary and secondary sources, using downsampling to produce a flat magnitude distribution. These choices were largely motivated by convenience as the necessary catalogues were already available. While the sampling ensures that the entire magnitude range is well represented, the implicit prior is obviously unrealistic (compared to the literature variables in the training set, which exhibit more natural magnitude distributions).

An updated version of the anonymous source training set was created after the run of GVD, keeping only sources that passed the GVD selection, but otherwise using the same sampling process. The disadvantage of the first version was that most sources in this set had already been discarded by GVD. Consequently, their inclusion had little effect, as the classifier would never encounter them in practice. Both versions were used (Sect.~\ref{sect:training:merging}).

\subsection{Classes} \label{sect:training:classes}

\begin{figure}
\includegraphics[width=\columnwidth]{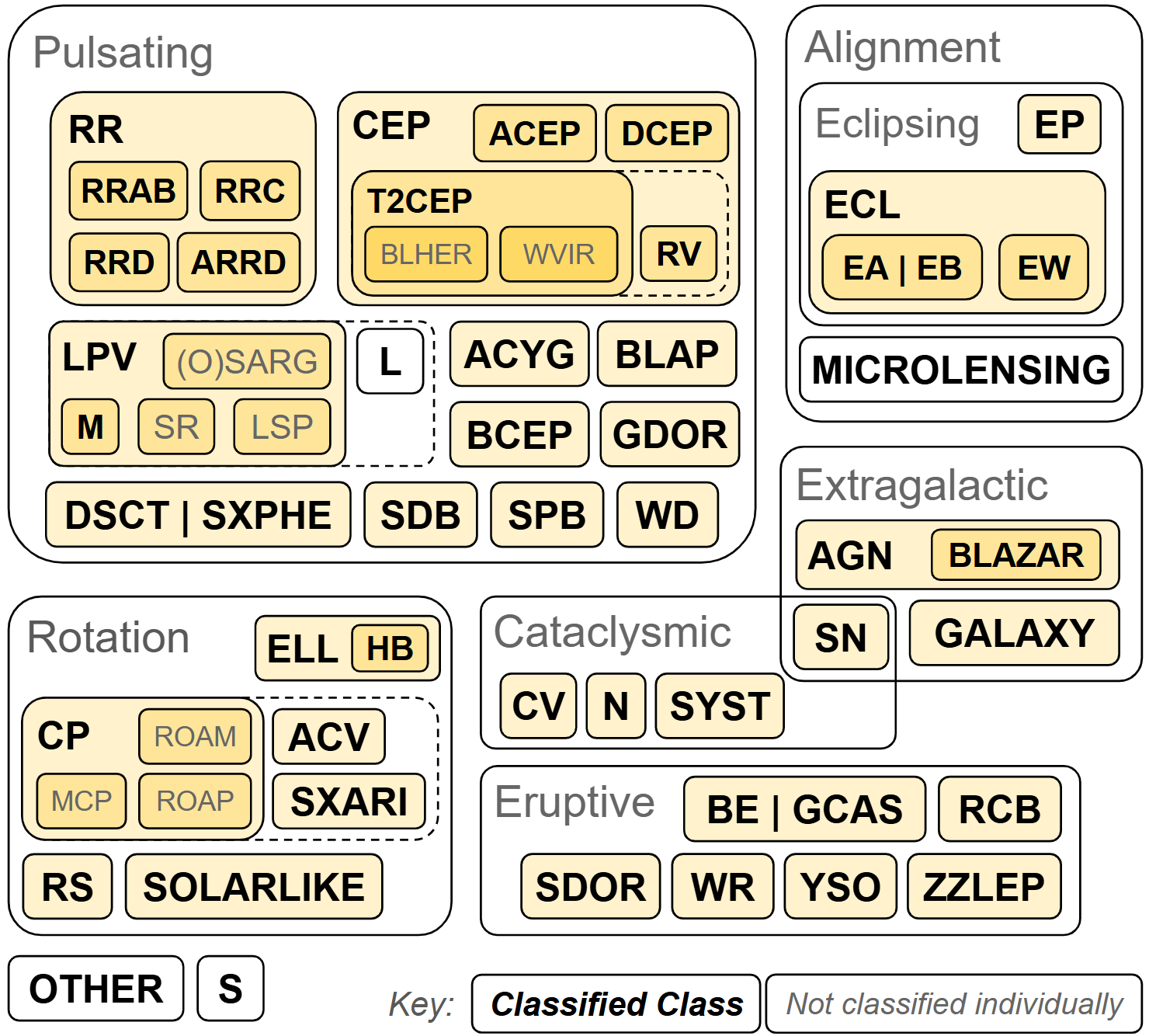}
\caption{Variability classes classified in \gaia DR4, grouped by astrophysical origin. Only classes in bold are classified individually; those that are greyed out are not published as separate classes. Not all subclasses are shown.}
\label{fig:variability_tree}
\end{figure}

That set of classes classified in DR4 is shown in Fig.~\ref{fig:variability_tree}. Classes are grouped by the source of their variability, inspired by the variability tree of \citet{eyermowlavi2008tree}. Some classes contain additional subclasses that are not shown (and are not classified individually); the full set of literature subclasses included within each class is listed in Table \ref{table:training_references}.

Composite classes were constructed from their constituent subclasses, plus the composite class itself if it already existed in literature and had a defined training set. The choice of classes to merge was informed by both the astrophysical hierarchy and practical considerations of which classes could be separated using the \gaia data. The separability of classes was evaluated by early classification experiments.

The following groups from the DR3 taxonomy were split:
\begin{itemize}
  \item ACV|CP|MCP|ROAM|ROAP|SXARI: $\alpha^2$ Canum Venaticorum (ACV) and SX Arietis (SXARI) stars are taken as separate classes, while the remaining classes of chemically peculiar stars now have the label CP, including those that are magnetic (MCP) and rapidly oscillating Am- and Ap-types (ROAM and ROAP);
  \item BE|GCAS|SDOR|WR: S Doradus (SDOR) and Wolf-Rayet (WR) stars are classified individually, while B-type emission line (BE) and $\gamma$ Cassiopeiae (GCAS) stars remain grouped as BE|GCAS;
  \item CV: Novae (N) are separated from other types of cataclysmic variables (CV); 
  \item DSCT|GDOR|SXPHE: $\gamma$ Doradus (GDOR) stars are separated from $\delta$ Scuti (DSCT) and SX Phoenicis (SXPHE) stars.
\end{itemize}

New classes were added for blue large-amplitude pulsators (BLAP), slow irregular variability (L), and ZZ Leporis (ZZLEP). There is expected to be a significant overlap between L and LPVs, as the L label in literature is often due to there being insufficient data to determine a period or a more precise classification.

Some subtypes of previously classified classes were added while keeping their superclasses:
\begin{itemize}
  \item RR Lyrae (RR): fundamental-mode (RRAB), first-overtone (RRC), double-mode (RRD), and anomalous double-mode (ARRD) subtypes;
  \item Cepheids (CEP): anomalous (ACEP), classical (DCEP), Type II (T2CEP), and RV Tauri (RV); T2CEP includes BL~Herculis (BLHER) and W~Virginis (WVIR);
  \item Long-Period Variables (LPV): the Mira (M) subtype was added, but not others such as semi-regular (SR), small-amplitude red giants (SARG), or long secondary period (LSP);
  \item Ellipsoidal (ELL): heartbeat (HB) subtype;
  \item Eclipsing (ECL): split into contact (EW) and non-contact (EA|EB) types, following \citet{glowacki2024oglebinaries};
  \item Active Galactic Nuclei (AGN): BLAZAR subtype.
\end{itemize}
For these, training sets were created for both the merged class (sources labelled as either the superclass or one of its descendants) and the subclasses. Classes do not form a complete hierarchy - that is, no models were trained for non-Mira LPVs, non-blazar AGN, or non-heartbeat ELL.

Other classes remained the same as DR3:
\begin{itemize}
  \item $\alpha$ Cygni stars (ACYG);
  \item $\beta$ Cephei stars (BCEP);
  \item exoplanetary transits (EP);
  \item galaxies with spurious variability (GALAXY); 
  \item microlensing events (MICROLENSING);
  \item R Coronae Borealis (RCB);
  \item RS Canum Venaticorum stars (RS);
  \item short timescale variables (S);
  \item subdwarf B stars (SDB);
  \item supernovae (SN);
  \item variability due to chromospheric activity including spots, flares, and longer term variation (SOLARLIKE), renamed from SOLAR\_LIKE in DR3;
  \item slowly pulsating B stars (SPB);
  \item symbiotic stars (SYST);
  \item variable white dwarfs (WD);
  \item young stellar objects (YSO).
\end{itemize}
The S classes is notable in that it is compatible with many types of variability, somewhat independently of the hierarchy shown. It should also be noted that the SOLARLIKE class is distinct from the class of solar-like oscillators in astroseismology \citep{aerts2021astroseismology}, and that its training set largely consists of generic rotational types, despite its position in the hierarchy of Fig.~\ref{fig:variability_tree} as a distinct subclass of said type .

\subsection{Merging} \label{sect:training:merging}

For each target class, a binary training set was created, consisting of positive examples belonging to that class and negative examples drawn from all other classes. This approach offers increased flexibility compared to a single multiclass training set in that it allows for a source to have multiple labels or to be excluded from the negative set for certain positive classes.

Positive classes were limited to 100\,000 instances for each of the class itself and its subclasses (in the case of composite classes). Within each negative-class mixture, individual classes and subclasses were limited to 15\,000 instances. The only exception was the anonymous source category, for which 30\,000 primary and 30\,000 secondary sources were included, yielding a total of 60\,000 instances. Since subclasses were counted separately in both the positive and negative mixtures, certain superclasses with many subclasses (such as LPV) could be represented by a correspondingly larger number of instances. For the majority of classes which have fewer than 15\,000 training instances, the limit meant that the set of sources used was the same; only larger classes were trimmed by random downsampling to keep the total size of the training set for each model within the limit supported by the pipeline, and to avoid more extreme class imbalance.

Sources with conflicting types in the literature cross match were removed in cases where the conflict spanned the positive-negative boundary. For example, a source classified as both ECL and RR in literature would not be included in the training sets for either of those classes, but could be a negative example for the LPV training set, since both classes are part of the negative class mixture for LPV. The L and S classes were only included in the negative class mixture when they were clearly incompatible with the variability timescale of the positive class. For example, S could be a negative classes for LPV but not for ECL. That said, all known types were used as negative examples for the L and S training sets, as the aim was to only fall back to these classes when there was no more informative option. Dropped classes, whose classification results were not published, were also included in the negative classes for other types. Given their small size, they are expected to have little influence on the results; indeed, they were dropped precisely because preliminary experiments showed their impact to be negligible.

For classes that are subtypes of other variability types, the negative sample only included sources that had literature labels corresponding to different subtypes (siblings and their descendants), or were not the parent class or another ancestor. For example, in the M training set, sources labelled as SR were included in the negative set, but not those whose most specific label was LPV. In general, the unions of the subclass training sets do not match those of their superclasses, because not all instances have precise subtype labels. We do not use hierarchical classification, but in hierarchical classification schemes this is referred to as the "inclusive" strategy \citep{silla2011hierarchical}.

The post-GVD anonymous selection (50\,000 primary and secondary sources labelled as variable by GVD, for a total of 100\,000) was only used as the positive class of the OTHER one-versus-rest classifier; otherwise in the negative class mixes the pre-GVD selection was used (containing sources that GVD would label as constant). This was a practical decision due to time limitations and to avoid inconsistencies with the SOS inputs. Since the classifier in practice never sees these GVD constant sources, we ignore the difference in composition and assume that the difference in prevalence of unknown GVD variables between each set effectively only changes the prior, similarly to the training sets for other large classes. Combined with the GVD detection rate, the prior odds for the anonymous class in this new training set increased by roughly a factor of ten.

\section{Features} \label{sect:features}

The classification relied on an extensive feature set. This section focusses on the main categories of features and the motivations for including them, especially those that are new in this data release. The complete list of the features is in Appendix \ref{appendix:features}. Select features, related to source environment, period search, and modelling, is published for all \fieldName{VARIABLE} sources in the \fieldName{vari_classifier_feature} table in the \gaia Archive.

The feature set consists of 158 unique features, representing a significant increase compared to the 28 features used in DR3. No dedicated feature-selection stage was performed, as the computational cost of such analyses is considerable for the large number of classes and classifiers involved. Moreover tree-based models such as XGBoost naturally perform feature selection as part of the model construction, mitigating the impact of uninformative features. Nonetheless, it remains important to avoid features that encode undesirable training-set biases, particularly with respect to sky distribution.

\subsection{Source features}

Many features are not related to the variability of the source. Instead they are derived from its mean photometry, its astrometry, aspects of the data processing, and the properties of its on-sky neighbours.

In addition to the usual colours derived from \gmag, \gbp, and \grp, we calculated synthetic colours \citep{DR3-DPACP-93} in various bands using the mean XP spectra and the GaiaXPy tool. Following \citet{andrae2023xpmetallicities}, we also introduced normalised XP spectra coefficients (the continuous spectrum representation), though we kept only the first ten from each spectrum in order to avoid them dominating the feature selection. A flag indicating photometric secondary sources was also included.

Astrometric features were related to parallax, proper motion, and astrometric goodness-of-fit. Absolute magnitude was included along with $2\sigma$ bounds based on the parallax uncertainties. Some or all of these features were missing in the case of non-positive parallaxes. There was no correction for the zero point.

A source's environment in the sky was taken into account by calculating the median colours and the source density using its on-sky neighbours within up to a 100\arcsec\ radius. Median colours are roughly indicative of extinction. Density can be particularly helpful for isolating extragalactic objects, which are expected to be found in regions with fewer sources, further away from the Galactic plane; it was used in the validation selection of DR3 but not as a model feature. It can also be indicative of crowded fields which may affect source photometry.

\subsection{Time series features}

Most time series features considered the \gmag band, which usually contains the strongest signal. These include measures of amplitude and scatter, distribution shape, smoothness and temporal correlation (e.g. the Abbe value) and variability significance relative to measurement uncertainties \citep[e.g. the Stetson index;][]{stetson1996index}. We also included percentile-based ranges in the \gbp and \grp bands and the colours derived from them. Colour variations are associated with certain types of variability (notably pulsation), while inconsistencies in amplitude between different individual bands can indicate spurious variability. The duration of the time series, which was used as a feature in DR3, was dropped in this iteration because it introduced visible scanning law patterns for certain classes (but was used as a cut in the selection of best supernova candidates). Future developments could benefit from additional features designed to characterize slowly varying non-periodic variables and transients.

\subsection{Period search}

The determination of the correct frequency of a periodic variable is complicated by noise, sampling, and the limitations of the period search method. Some of these limitations stem from uncertainty about the morphology of the light curve, which is in turn tied to the class of the variable. Rather than considering a single "best" frequency, we include features derived from the time series folded with multiple candidate frequencies and rely upon the classifier to extract the most useful information.

The primary period search method remains the Generalised Lomb-Scargle periodogram \citep[GLS;][]{zechmeisterkurster2009gls}. Relative to DR3, the frequency search range was extended towards lower frequencies, spanning 0.0004 to 25~d$^{-1}$, corresponding to periods of just under 1 hour to 2500 days. The frequency grid was also refined slightly: a step size of $2.5 \times 10^{-5}$~d$^{-1}$ was adopted, equivalent to a phase drift of 5\% over the 66-month DR4 observing baseline. Points are not weighted by photometric uncertainties, and no de-trending is applied, as both extensions were found to have mixed results. As with DR3, the frequency range was split at 0.1~d$^{-1}$ and 1~d$^{-1}$, and peaks within these ranges considered separately.

\begin{figure}
\includegraphics[width=\columnwidth]{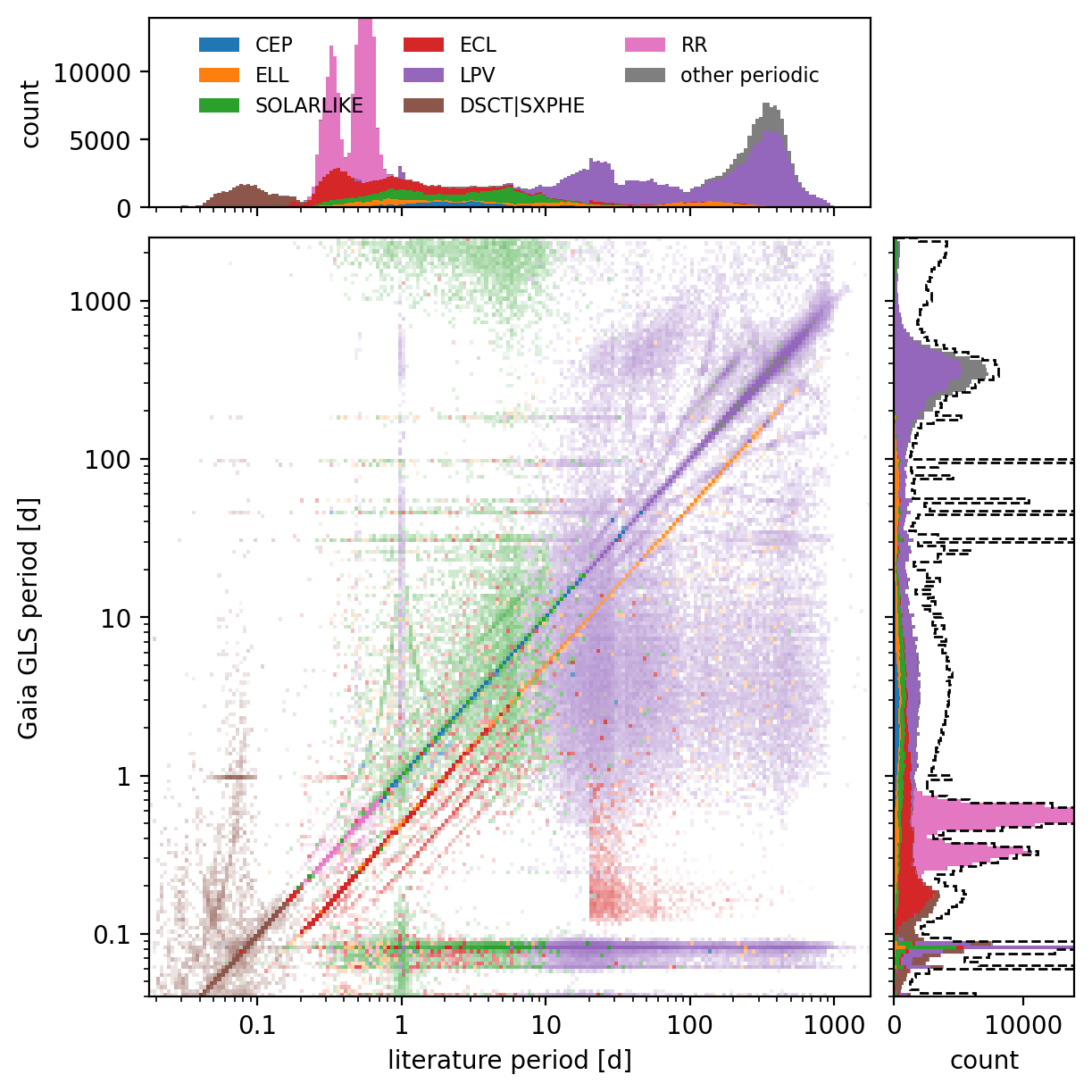}
\caption{Dominant period identified in \gaia \gmag time series for the largest classes in the training set, compared to the periods of those objects in literature. The vertical histogram above shows the distribution of literature periods, coloured by training label, while the horizontal histogram on the right shows the distribution of \gaia periods, including those for non-periodic sources indicated by the dashed black line. Counts in both one-dimensional histograms are clipped for legibility. The colours in the two-dimensional histogram have the same meaning as in the one-dimensional ones, except that pixels are coloured by taking the training class of a random source in each two-dimensional bin (effectively, dithering). The lightness of the pixels is indicative of the logarithm of the source count in each bin, with lighter pixels representing fewer sources.}
\label{fig:period_search}
\end{figure}

The recovery of literature periods is shown in Fig.~\ref{fig:period_search} for those sources in the training set (Sect.~\ref{sect:training}), coloured to indicate the locations of the largest classes. A few features are noteworthy. Periods that match literature (or a multiple thereof) lie on diagonal lines, with eclipsing and ellipsoidal systems having literature periods corresponding to their orbital periods, which are typically twice their photometric period.
Ground-based aliases are visible as curved lines, notably around one day and half a year. Finally, many sources end up in the high-frequency regime, even more so sources that are not periodic (indicated only in the vertical histogram on the right). The recovery with GLS is 73\% over the entire periodic training set.

GLS implicitly assumes that the variability is sinusoidal, which does not match the morphology of many light curves, such as those of detached eclipsing binaries. A more flexible metric is the Lafler-Kinman (LK) statistic \citep{laflerkinman1965statistic}, which corresponds to the Abbe value of the phase-folded light curve, with a smoothly varying light curve having a lower value, regardless of its morphology. \citet{sahavivas2017hybrid} suggest a hybrid approach, essentially dividing the GLS periodogram by the LK periodogram. We adopt this hybrid method (using the \gmag band time series, without weighting), with a modification: for a given frequency, we compute the LK statistic at both that frequency and at half its value, and use the minimum of the two as the denominator. This strengthens the signal from eclipsing binaries with unevenly spaced eclipses or different eclipse depths.

In practice, the LK statistic is more expensive to compute at each test frequency and also requires finer sampling as it is more sensitive to the exact ordering of points in the phase-folded light curve. To avoid computing it over the entire range, we adopt a refinement approach. The frequency range is first divided into 16 logarithmically spaced bins, from which the highest 16 GLS peaks are extracted. The modified hybrid power is then computed in a narrow frequency window around each of these peaks, for 100 frequency steps on each side with a step finer by a factor of 5 than that used for GLS ($5 \times 10^{-6}$~d$^{-1}$, a 1\% change in phase over 66 months). The highest power is chosen from all of the points in all of the bins. In experiments with literature period recovery, we found the efficacy of this approach to be very close to that of computing the entire hybrid periodogram, with much reduced cost. On the training set it increases the period recovery by 1.5 percentage points compared to GLS, mostly driven by the improved recovery for eclipsing binaries. Even if it does not change the chosen frequency, the refinement step is useful as it optimises the LK statistic, better measuring the optimality of the folded light curve and distinguishing between correct and incorrect periods.

Though multiple periods are considered, the period search features are not suitable for multi-frequency sources such as double-mode RR Lyrae. For these sources, either frequency may be detected, and the classifier must learn to recognise both. Likewise, the classifier must learn to recognise aperiodic sources for which the period-derived features are largely irrelevant. Many such sources have periods around the prominent spikes visible in the right histogram of Fig.~\ref{fig:period_search}, or, in the case of strong trends, close to the upper bound of the search range.

\subsection{Modelling}
Three-term Fourier models are also fitted in the \gmag band at the dominant frequency from GLS period search as well as half of its value. The models are linear, with the frequency taken as fixed. The amplitude, amplitude ratios and phase offsets of these models are used as features, and are also published in \fieldName{vari_classifier_feature}. Since the Fourier coefficients are neither regularised nor constrained by priors, and the sources themselves may not even be periodic, the resulting models may have unphysical parameter values for some sources. The number of harmonics is fixed rather than determined from data, so a three-term model may also not be optimal for all sources. The model at half the dominant frequency is intended to help with sources such as ellipsoidal and eclipsing binaries \citep[][respectively]{DR4-DPACP-266, DR4-DPACP-264}, for which the dominant GLS frequency is often half that of the orbital period.

\section{Classification models} \label{sect:models}

For each target class, we trained a binary (one-versus-rest) eXtreme Gradient Boosting \citep[XGBoost;][]{chen2016xgboost} model. In tests, XGBoost was found to outperform the Random Forest method \citep{breiman2001random} used in DR3. The single model per class contrasts with the multi-model and meta-classifier approaches of DR3, and also offers benefits and drawbacks compared to using a single multiclass model for all classes.

A key benefit is the flexibility afforded by the separate training sets, which allows not only rebalancing but also different choices of the negative class composition depending on the type, as described in the previous section. The features and hyperparameters can also be chosen independently (though in practice only a single hyperparameter was tuned), for example enforcing simpler models for smaller classes in order to reduce overfitting.

From an operational standpoint, individual one-versus-rest models are also much quicker to train, allowing for faster iteration for individual classes. Small adjustments to training sets or model configuration that only affect a subset of classes do not require retraining everything. The main drawback is the large number of resulting models, which balloons the complexity of configuration management, result tracking, and bookkeeping, although many of these tasks can be automated.

A downside is that scores of any given instance are not normalised to sum to 1. The sum may be close to 1, particularly if only a single class is scored highly, but this is not guaranteed, due to randomness and also differences in training set which cause inconsistencies between the effective class priors of each model. Normalisation is straightforward to fix, though it should be based on log-odds and softamax rather than the sum of the scores themselves (Appendix \ref{appendix:calibration}).

There can be performance benefits to training a model in a multiclass manner, but this depends on the model type. Some multiclass models are actually implemented as multiple independent one-versus-rest models under the hood, such as some implementations of Random Forest, in which case there is no benefit. On the other hand, deep learning models learn features in early layers can be applied across all classes. The decision trees in our XGBoost model are binary, but the loss function itself is multiclass (so it determines the loss after the class scores have been combined via softmax), which changes how the model is optimised, particularly with respect to training instances that no one-versus-rest model scores highly. Even if normalisation is enforced, the combination of one-versus-rest models may not be optimal for a multiclass objective in the way that a natively multiclass model is. This merits further experimentation.

Though some classes have hierarchical relationships, the model is not hierarchical, so subclass classifiers neither benefit from nor are constrained by the superclass classifications. Thus results can be inconsistent, for example with subclasses having higher scores than their parents, due not only to differences in training sets but to randomness and a lack of normalisation. Subclass scores can be normalised when all of the child classes are classified separately.

\subsection{Training}

The XGBoost models were trained via the H2O platform \citep{h2oplatform}, taking advantage of GPU acceleration to speed up the training. The configuration, in particular the random seed and the ordering of the training set, was fixed for repeatability.

While the independence of the classifiers would allow class-specific feature sets, a common feature set was adopted throughout. Given the large number of models, exhaustive feature-selection studies were computationally prohibitive in this iteration. As seen in Sect.~\ref{sect:results}, it is very likely that certain classes would have benefited from the removal of more extraneous features.

Hyperparameters were also not varied between models, except for the number of trees, which was chosen per-model via the cross-validation procedure described in the following section. Limiting the number of trees while holding the other parameters fixed caps the complexity of the model and thus helps it generalise better. The performance of the model was evaluated on a held-out validation set as more trees were added. Training was halted when the validation performance stopped improving (typically the performance on the training set would continuously improve and even approach perfection). The optimal value of the number of trees found via this procedure was then used in the training of the final model. As there was not another independent validation set to evaluate the performance of the model trained with the optimal number of trees determined via this procedure, the performance estimate of that model is likely biased slightly positively relative to its true value.

\subsection{Validation} \label{sect:validation}

\begin{figure*}
\centering
\includegraphics[width=0.95\hsize]{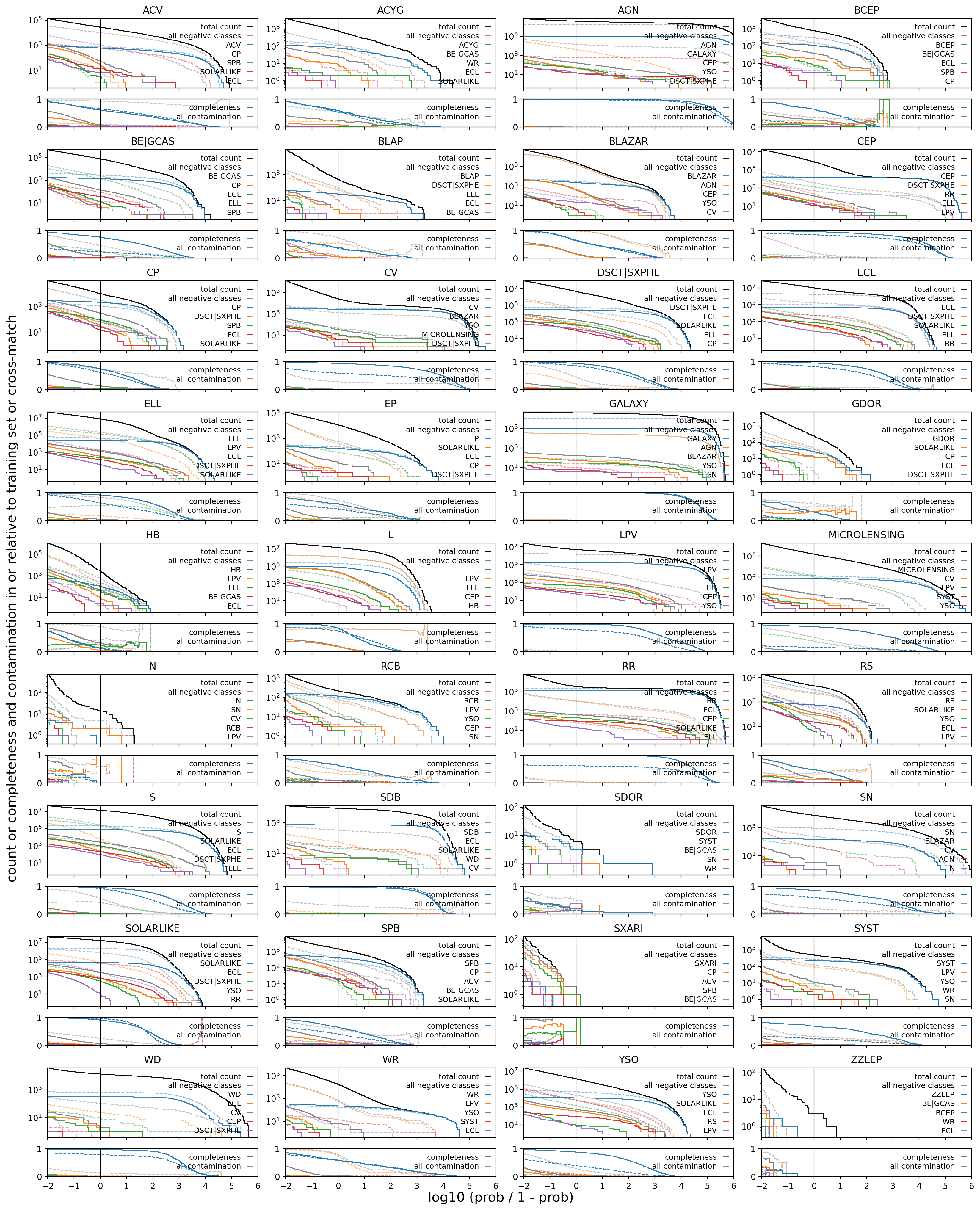}
\caption{Class counts, completeness, and contamination based on the training set (solid lines) and cross-match catalogue (dashed lines). Each class is associated with two plots. The top plot shows the counts, on a logarithmic scale, as a function of a threshold on the base-10 logit of the classifier score. The black line shows the total count. Counts of known instances with matching labels are blue lines, and counts of known instances with incompatible labels in the training set or literature are totalled in grey lines, with individual counts for the top four confused classes in other colours. The bottom plot shows the completeness versus known instances of the class, and the contamination (counts of instances of each type divided by count of labelled instances retrieved) for the same classes, using the same colours. The vertical line at a logit value of 0 corresponds to a score of 0.5.}
\label{fig:training_xm_both}
\end{figure*}

Accurately estimating the performance of a machine-learned model requires evaluating the model on test data that were not used for training. The discrepancy between training and test performance, known as overfitting, tends to increase when the model is complex (such as XGBoost) and when the training set is small. Early stopping is designed to reduce this discrepancy but it exists nonetheless. We evaluate the model performance via cross-validation, splitting the training set into five disjoint parts (or "folds") and training models on each set of four folds while using the remaining, unseen one as a test set. In this manner the entire training set can also be used for testing (more folds is generally better; five was chosen to save time). The final model was trained on all of the training data but otherwise identical to the intermediate models.

Models are trained on real sources, most of which are included in the published results, both in the classification tables and downstream. This means that the biases that we seek to avoid in the evaluation also exist in the published results. In practice the models tend to fit the training data very well, which means that they reproduce the training labels with high certainty. This has several implications. First, the classifier scores of training sources are not comparable to those of other sources, introducing biases in selections and in estimates of completeness and purity. For most classes, the majority of known instances are used in training, so these effects can be significant. Second, sources tend to keep their training labels in the output; for very small classes the classifier can even "memorise" the labels. When the training labels are incorrect, this causes sources to be mislabelled and missed. With this in mind, cross-validation scores of training sources are used everywhere such sources appear in the analysis of this work; they were also used for downstream dependencies and published as a separate nominal classifier (Sect.~\ref{sect:output}).

There are many metrics for summarising model performance. It is important to choose those that are most relevant to the scientific objective. Accuracy has limited use, especially in highly unbalanced situations. Area under the curve (AUC; of true versus false positive rate, or precision versus recall sampled at different thresholds) improves on some of its limitations. Both of these metrics can be noisy because they can be affected by small changes in scores (in the case of accuracy) or ordering (for AUC). Log loss measures how close the probabilities given by the models are to the true ones (0 and 1 in the case of binary labels). It is the objective function for many types of machine learning models, including XGBoost. 

For early stopping we used log loss due to its stability. For scientific applications, the most relevant is usually the level of contamination at a given completeness (or vice-versa). It is important to consider which set of objects these metrics are evaluated on, particularly as the training set does not reflect the true class distribution, not only at the level of the balance between positive and negative classes, but also their composition compared to reality. The cross-match catalogue, though less reliable, offers an alternate point of reference.

Counts of known instances retrieved as a function of score threshold are shown in Fig.~\ref{fig:training_xm_both}, for the 36 classes that were considered in the best class selection (Sect.~\ref{sect:results:bestclass}). The remaining classes are shown in Fig.~\ref{fig:training_xm_both_extra}. Counts are also shown as a proportion of known instances (completeness), and a proportion of returned instances (contamination). They are broken down by the most prevalent contaminating classes. Besides the total count, which is based on the entire variable set and discussed further in the following section, counts are drawn from the training set and the cross-match catalogue.\footnote{Supernovae in the literature comparisons in this work are supplemented by the Open Supernovae Catalogue \citep[][]{2017ApJ...835...64G}, which was not included in the cross-match of \citet{gavras2023xm}.} The classifier score is expressed as a logit (exceptionally in base-10) to show more detail at higher classifier confidence levels (e.g. logit values of 1 and 2 correspond to confidences of 0.91 and 0.99 respectively).

The greater inclusivity of the cross-match selection leads to lower completeness rates and a higher estimate of the contamination. Note that the completeness is not relative to entire literature catalogues, but only to the subsets that were successfully cross matched, so if a source is not recovered it is either missed at the GVD stage or by the supervised classification. The change in contamination estimates between training and cross-match is most notable for the largest contaminating classes, such as eclipsing binaries and RR Lyrae. One can note the difference in estimated contamination of RR Lyrae from eclipsing binaries, and of Cepheids from RR Lyrae, between the training sets and the cross-match.

\subsection{Calibration} \label{sect:calibration}

The calibration of a model is defined by how well the certainty of its predictions corresponds to the actual likelihoods \citep{degroot1983calibration}. For example, 90\% of the cases in which a well calibrated model assigns a score of 0.9 should be true positives. A model can be accurate but poorly calibrated (underconfident), and vice-versa (a trivial model returning class priors is perfectly calibrated but useless). Usually the calibration is evaluated by binning predictions on a test set by probability, and comparing the actual frequency of positive labels to what would be expected for the bin \citep[e.g.][and references therein]{guo2017calibration}. A plot of these values is a reliability diagram, with predicted probabilities on the x-axis, and the true, empirical likelihood on the y-axis. Perfect calibration results in a diagonal line at 45 degrees.

\begin{figure}
\includegraphics[width=\columnwidth]{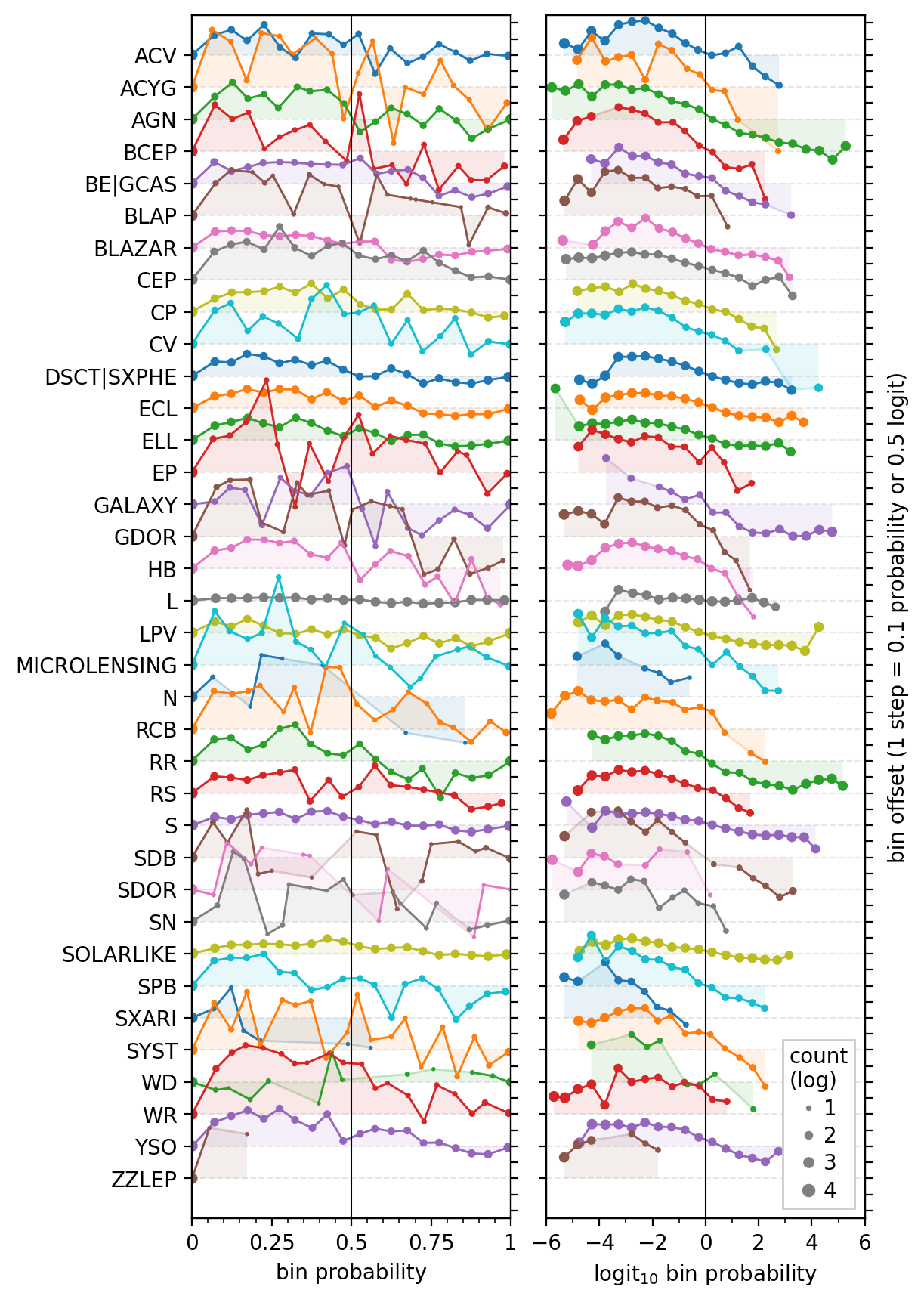}
\caption{Reliability diagrams of the training classes. Sources are binned by their cross-validation scores and compared to the proportion of positive examples of each class falling in that bin.
The perfect calibration is subtracted, and the different classes are plotted stacked above each other on the same axes. Markers are centred on the mean x-value in each bin and scaled by the logarithm of the number of sources in the bin. Empty bins are indicated by semi-transparent lines. The left plot shows the bins and offsets in terms of probability, while the right shows them as log-odds (using base-10, equivalent to multiplying the usual logit function by $\ln 10$). The ticks on the right sides of the plots indicate offsets of 0.1 in probability or 0.5 in log-odds.
}
\label{fig:reliability_diagram}
\end{figure}

The reliability diagrams of the models for the different classes are shown in Fig.~\ref{fig:reliability_diagram}, based on the cross-validation results from the training set. Here the perfect calibration (the mean score) is subtracted from each bin so the distance above or below the horizontal line represents the offset in each bin (above the line indicates that there are more positive examples than expected; below indicates fewer). Binning is done both by probability on the left and base-10 log-odds $\log_{10} ( p / (1 - p) )$ on the right; the latter shows more detail where the confidence of the model is very high, which is the case for most predictions coming from XGBoost. The size of the markers indicates the logarithm of the counts in each bin; the highest concentration is close to zero because the training set generally contains many more negative examples of each type than positive.

The models are over-confident, which appears as a sinusoid on the left plot and a line sloping downwards on the right. This is especially the case for smaller classes, though their plots are noisier due to fewer sources being available in each calibration bin. The best-calibrated classes (such as ECL, LPV, L, and SOLARLIKE) are larger, but not all large classes are well-calibrated. AGN and RR, for example, have odds that are wrong by a factor of ten at extreme values, meaning a score of 0.999 only corresponds to 99\% purity, or that a score of 0.001 has a 1\% chance of being a false negative. Such scores should not be taken at face value.

While various post-processing methods exist to improve probability calibration (Appendix \ref{appendix:calibration}), the resulting calibration is only as reliable as the representativeness of the data on which it is learned. As the true distribution of classes can be vastly different from that seen in training, the confidence of the predictions is expected to be much less reliable. For example, in Fig.~\ref{fig:training_xm_both} the number of sources assigned a score greater than 0.5 for some classes is vastly larger than the known population, in which case one must ask if indeed 50\% of these sources can realistically be true positives.

\section{Results} \label{sect:results}

The classifiers were run on all of the nearly 278~million sources classified as \fieldName{VARIABLE} by GVD. Total counts of candidates for each class as a function of score threshold are shown as the black lines in Fig.~\ref{fig:training_xm_both}. Over 81~million had at least one class with a score greater than 0.5 (not counting OTHER). We will focus in this section on a few aspects of the results, as a complete exploration is beyond the scope of this work.

\subsection{Best class} \label{sect:results:bestclass}

The published best class nominally represents the "best" result from the supervised variability classification. In \gaia DR3 this field and its associated score comprised the entire output of the module. With all of the classification results and time series data now published, the user is free to make their own selections, but the best class offers a simplified view of the classification results appropriate for defining first samples of candidates for different variability types, as well as for comparison to other surveys. The procedure was similar to that of DR3.

The best class was chosen from 36 different classes. The class OTHER was not considered as a best class; nor were subclasses of other published classes, except for BLAZAR and HB, which were validated separately from their parent classes.

Candidates are selected independently for each class. The initial cut is on the classifier score, informed by completeness and contamination relative to literature as well as the total number of sources. For training sources, two scores are available, being the score from the final model or the more realistic score from cross-validation, discussed in Sect. \ref{sect:validation}. The best class selection used one or both of these scores depending on the class; in the case of some smaller classes, restricting to cross-validation scores on training sources would dramatically reduce the completeness with respect to the training set.

Additional criteria may be applied, including requirements on the number of observations as well as other source or time series properties. 
Such criteria can be used to remove sources with low signal-to-noise or poorly sampled light curves; for certain classes these sources can be assigned overly confident scores that lead to a rapid increase in the number of retrieved sources at lower score thresholds without a corresponding increase in completeness (particularly visible in Fig.~\ref{fig:training_xm_both} for the classes CEP, DSCT|SXPHE, and ELL). For smaller classes, the procedure could also include visual inspection of light curves. More details are in Sect.~15.4 of \citet{2026gdr4.reptE..15A}.

Sources that were given to SOS modules from any classifier, and not rejected by said SOS, are also included as candidates by this process. The match is not exact because Cepheid \citep{DR4-DPACP-275} and RR Lyrae \citep{DR4-DPACP-274} modules had inputs determined by source lists, and the Microlensing module \citep{DR4-DPACP-251} took input both from classification and a dedicated extractor.

\begin{figure}
\includegraphics[width=\columnwidth]{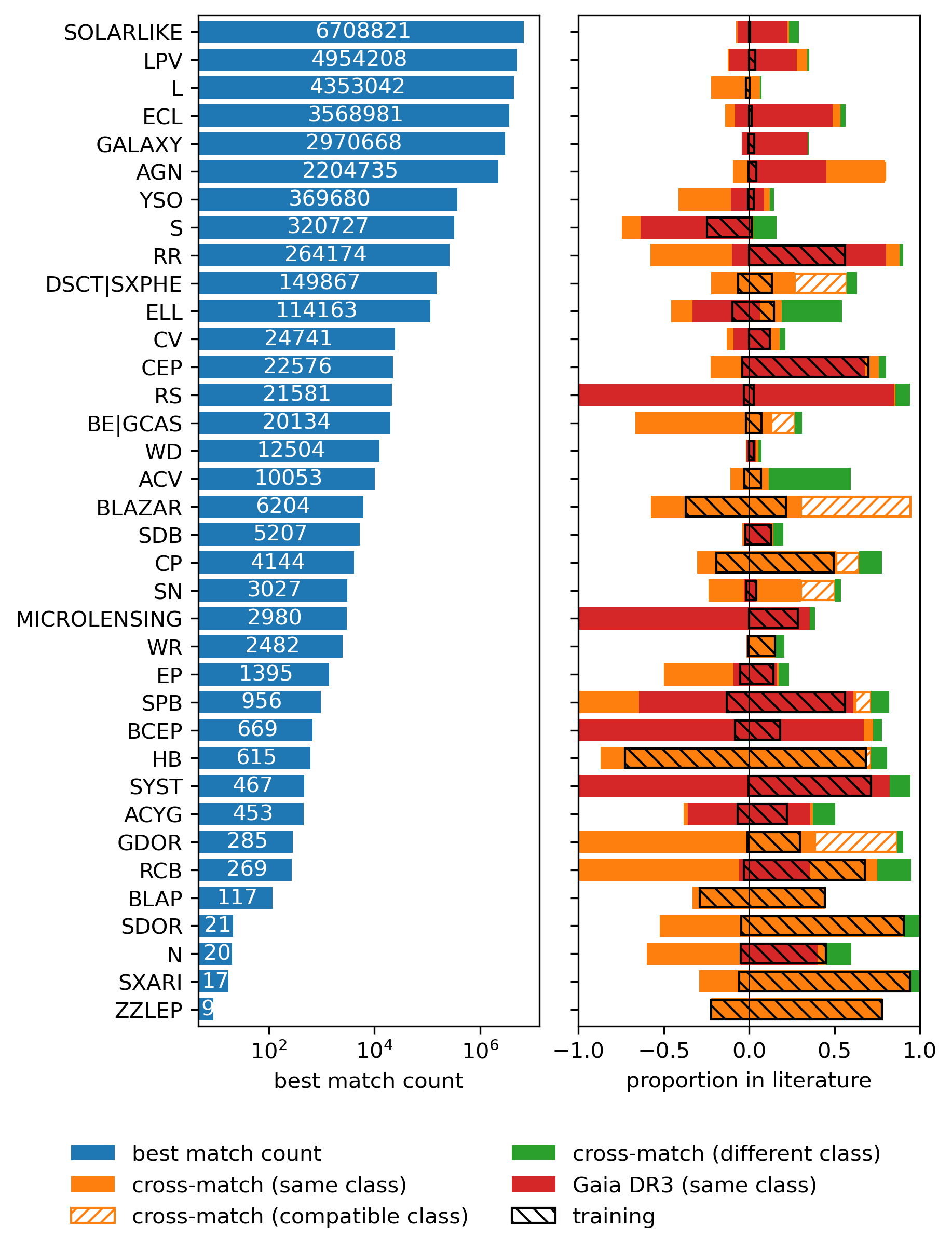}
\caption{Number of published "best class" instances of each type (left) on a log scale. On the right is the proportion of those instances that were already known in literature, split between those that were not previously published in \gaia DR3 (orange) and those that were (red), and those with differing types (hatched orange if compatible; green if not). The portions of the bars to the left of zero represent variable instances that were missed in the selection; in some cases they extend past the bounds of the plot, indicating that more literature instances were missed for a class than were published in total. Training sources are indicated by black hatched bars; the background colour of the bar is not meaningful (it does not reflect the split of the training set between \gaia and non-\gaia instances).}
\label{fig:class_counts}
\end{figure}

Afterwards, the single best class for a given source, if any, is chosen from the set of possible best classes by taking the class with the fewest candidates in total, corresponding to the inverse of the ordering in Fig.~\ref{fig:class_counts}. In this way, smaller and rarer classes are always prioritised, even in cases where their scores are lower. The exceptions are the L and S classes, which are assigned the lowest priority due to their lack of specificity and their compatibility with other classes. Outside of those classes, the effect of this procedure on the total number of candidates for each class is small, as overlaps are rare. 

Fig.~\ref{fig:class_counts} shows the counts of each best class and the proportion of known instances from literature, including previous \gaia data releases, as well as those from the training set. Missed instances that were classified as \fieldName{VARIABLE} but not assigned a best class are shown as negative values in the right plot, as a proportion of the number of assigned best class instances of each type. It is notable that for some of the classes, a significant fraction of the class is comprised of the training set (particularly the smallest classes), or of sources already in literature but with some other type (such as ELL, which contains many sources classified as ECL in literature, or BLAZAR, whose selection is dominated by sources already known in literature as AGN).

Best class assignments are given for 26~million sources, more than double the count of DR3. Naturally this increase is driven by the growth of the largest classes (SOLARLIKE, LPV, ECL, AGN), as well as the introduction of the L class which was not present in DR3.

\subsection{OTHER class scores} \label{sect:othersources}

The \texttt{prob\_other} score is intended to distinguish sources resembling known variability classes in the training set from the broader population of sources that are selected by GVD.
The training set for the OTHER classifier had a higher concentration of positive examples than was present in the negative class mix for other classes, and even this likely underrepresents its true prior relative to those classes. Thus it can be very useful to make cuts on \texttt{prob\_other} alongside those on the score assigned to the class of interest (if one does not take the approach of normalising the scores described in Appendix \ref{appendix:normalisation}). The cuts also reveal the influence of the class in general.

\begin{figure}
\centering
\includegraphics[width=\columnwidth]{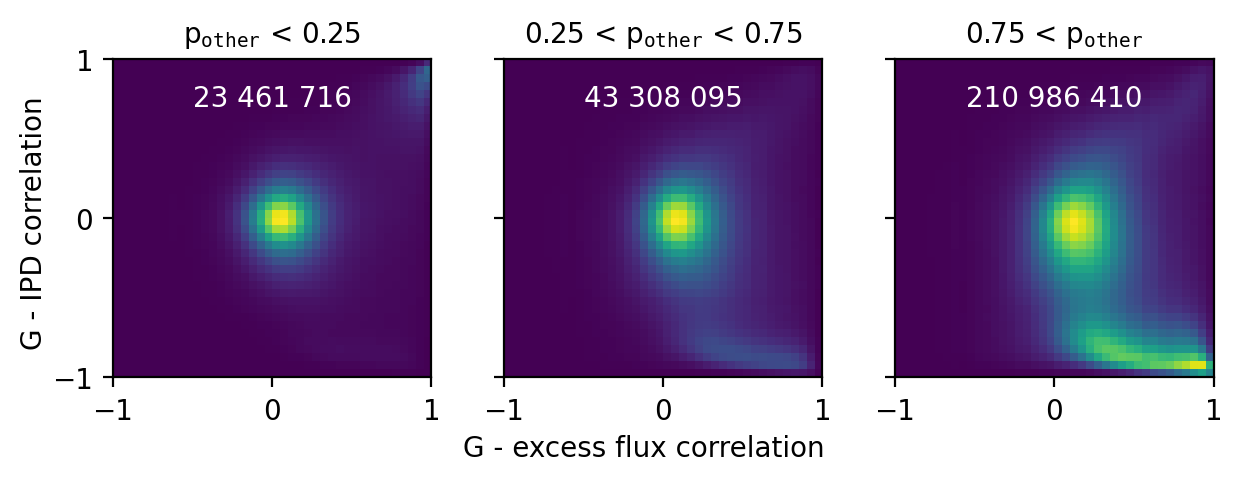}
\caption{Spearman correlations between G magnitudes and the IPD and excess flux, for different ranges of \texttt{prob\_other}. The white text shows source counts in each subplot.}
\label{fig:ipd_exf_correlations}
\end{figure}

Typically those sources with high scores for this class have features associated with spurious or random variability. Fig.~\ref{fig:ipd_exf_correlations} shows distributions of the Spearman correlations between \gmag and the IPD (\fieldName{r_ipd}, defined by a cosine fit to the goodness-of-fit as a function of the scan angle) and \gmag and excess flux (\fieldName{r_exf}, the difference in the photometry derived from \gmag and from the sum of \gbp and \grp) for different ranges of \fieldName{prob_other} (the score from the OTHER classifier). A feature is visible in the lower right at greater values of \fieldName{prob_other} (centre and right subplots), which is typically associated with spurious signals from scan-angle effects and extended or blended sources. Sources in this region are often manually filtered by downstream analyses. Conservative thresholds on \texttt{prob\_other} (left subplot) largely remove this feature (along with most candidate variable sources).

\begin{figure}
\centering
\includegraphics[width=\columnwidth]{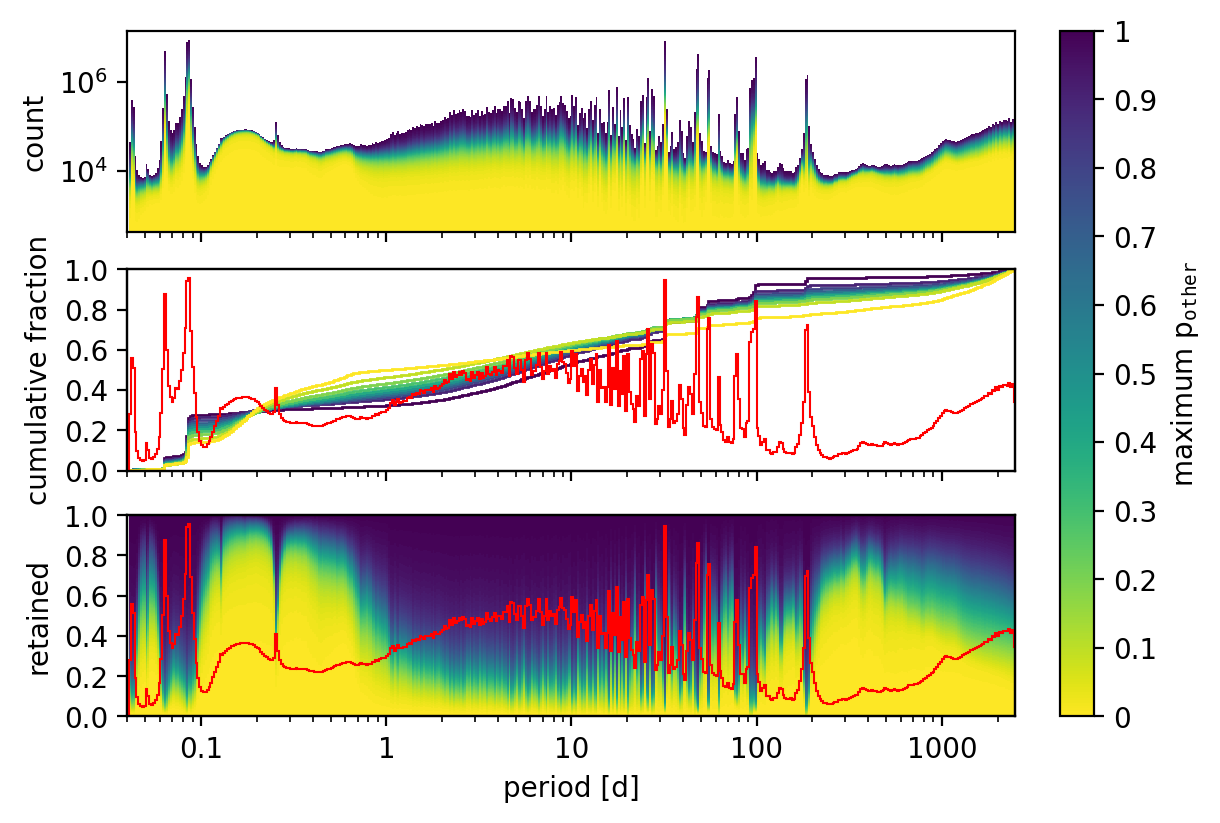}
\caption{Distribution of the dominant GLS period with different thresholds on \texttt{prob\_other}, for all candidate variable sources with at least 20 kept observations in \gmag and false-alarm probability (FAP) less than 0.01. Thresholds are represented by the colourbar on the right. The top subplot shows the counts in each bin on a log scale. The middle subplot shows the cumulative density at different thresholds. The bottom subplot shows the fraction of retained sources in each bin. The red lines on the lower two subplots represent the period distribution of the full sample (the topmost values in the upper subplot).}
\label{fig:period_p_other}
\end{figure}

Fig.~\ref{fig:period_p_other} shows the period distribution of the entire candidate variable set as a function of upper limit on \fieldName{prob_other} (in contrast with the ranges in Fig.~\ref{fig:ipd_exf_correlations}). There are obvious spikes in the distribution which appear as a result of the \gaia scanning law, either from aliasing of low-frequency variability signals by the 4~d$^{-1}$ spin frequency and its harmonics or from spurious signals introduced by the observations themselves \citep{DR3-DPACP-164}. Such sources were known to pollute certain variability types in DR3 \citep{DR3-DPACP-79}. Cuts on \fieldName{prob_other} dramatically reduce these spikes without any additional special treatment and with minimal cost to completeness.

\subsection{High-signal sources}

To further explore the classification results we seek to start from a selection of sources based on the \gaia data rather than on literature cross matches. As an example we take periodic sources with high periodogram power, precise parallax measurements, and well-sampled light curves, using the following criteria:
\begin{itemize}
    \item top hybrid period less than 400 days;
    \item at that period, GLS power and LK statistic in \gmag, respectively:
    \begin{itemize}
        \item at least 0.8 and less than 0.2, or,
        \item at least 0.6 and less than 0.1;
    \end{itemize}
    \item parallax uncertainty better than 20\%;
    \item minimum of 20 kept observations in \gmag;
    \item minimum of 10 kept observations in each of \gbp and \grp.
\end{itemize}
The period limit is chosen to ensure good phase coverage, and to focus this analysis on the region where there are the most uncertain sources. Longer period sources are generally LPVs, and at periods close to the limit of 2\,500 days, the period may reflect a trend in the light curve rather than true periodicity.

\begin{figure}
\includegraphics[width=\columnwidth]{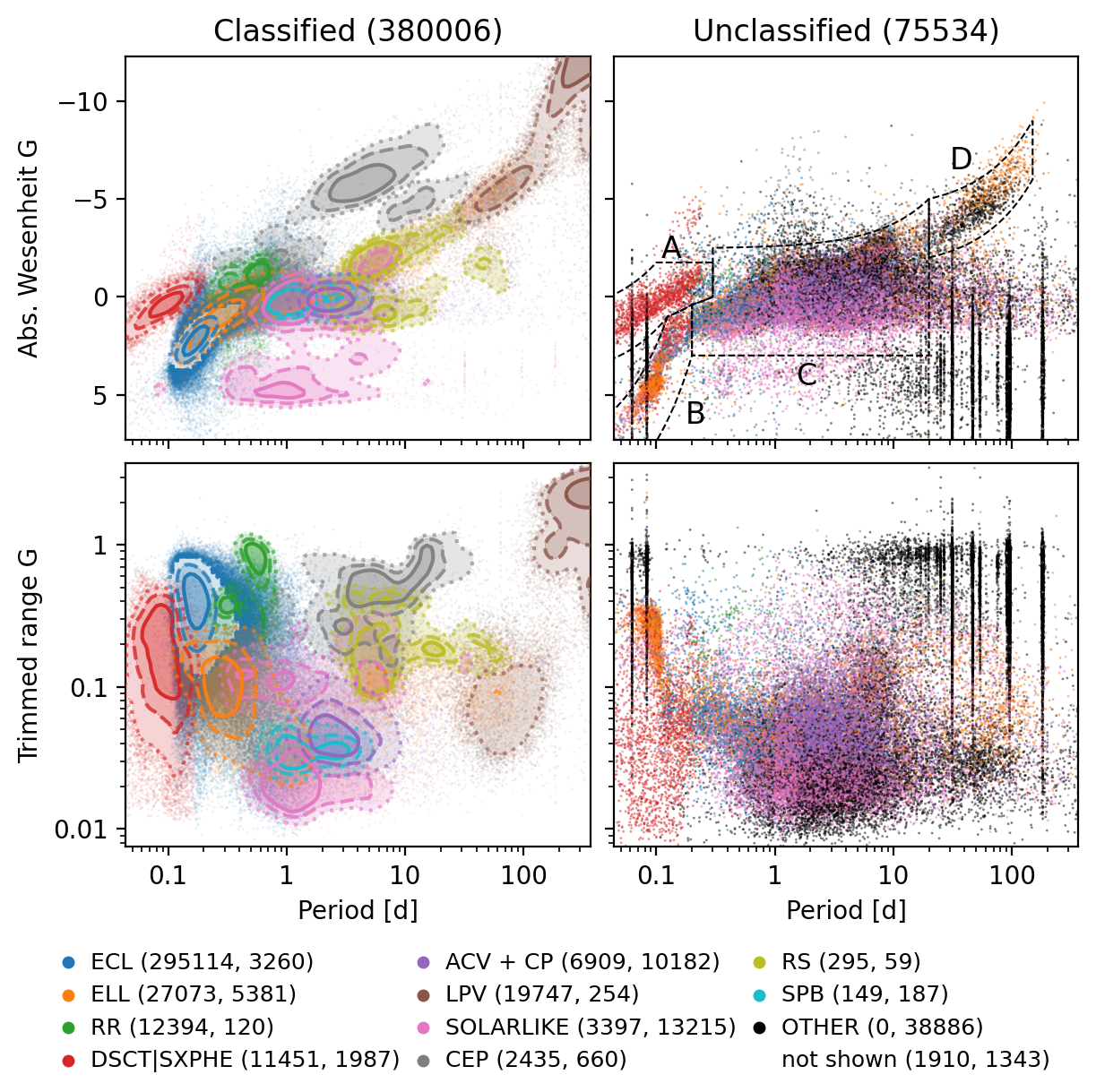}
\caption{Period versus absolute Wesenheit magnitude (with a coefficient of 2; upper plots) and period versus range (lower plots) for the source selection described in the text. In the left plots, the solid, dashed, and dotted contours enclose regions containing 25, 50, and 75\% respectively of the best class sample for each class, with sources in less dense regions shown as points. In the right plots, sources are shown as points coloured by the highest scored class. The regions denoted in the upper right plot are discussed in the text. The same colour scheme is used in all plots; the numbers in the legend refer to the counts of each class in the classified and unclassified samples (left and right plots).}
\label{fig:classified_unclassified}
\end{figure}

Of the 455\,540 sources selected in this way, 380\,006 have a best class assignment that is not L or S. Most are classified as eclipsing binaries, but there are also some pulsators and rotational variables. The distributions of these sources in the period-luminosity and period-amplitude diagrams are shown in the left plots of Fig.~\ref{fig:classified_unclassified}. Pulsating variables trace period-luminosity relations, as do short-period eclipsing and ellipsoidal binary systems. A blob in the centre (around an absolute Wesenheit magnitude of 0, with periods between 0.5 and 10 days) is dominated by rotational variables. For simplicity and as the classes largely overlap, in this section we group ACV and CP as ACV + CP.

On the right plots are those variables that do not have a best class (or have a best class of L or S), which comprise one sixth of the sample. The are coloured by the class having the highest probability, limited to those classes shown in the left plot, with the addition of OTHER in black. We divide the space into a few different regions for discussion, in particular to analyse whether the most likely classifications are correct and why these sources were excluded from the best class selections.

Region A corresponds to the DSCT|SXPHE period-luminosity relation and contains 1264 unclassified sources. Of these, two thirds have DSCT|SXPHE as the highest scored class. They appear genuine, but were rejected from best class selection because either the score was too low (less than the threshold of 0.9 that was used for the DSCT|SXPHE best class selection) or the OTHER score was too high (greater than the upper limit of 0.1 that was also imposed). Most of the remaining sources have OTHER, corresponding to the visible spikes associated with the satellite rotation period. 

Region B contains short period ECL and ELL variables, while the plurality (one third) of the unclassified sources have the most likely class ELL. Most of these are much fainter than the other sources in this sample, lying near the bottom of the main sequence. Sources received the best class ELL either with a score of at least 0.99 or through meeting certain modelling criteria in the compact companion SOS module. The SOS imposed a minimum orbital period of 6 hours (corresponding to a photometric period half of that, 3 hours), which is visible as the rather sharp division between the periods of classified and unclassified ELL candidates. Region B contains the same high frequency bands as region A, which are mostly associated with the OTHER class. It also contains a further several hundred DSCT|SXPHE candidates, which seem implausible if the parallaxes are correct, as well as a few hundred ECL candidates whose scores were not high enough to make it into the best class selection.

Region C contains rotational types. The top scoring classes are split between ACV + CP, SOLARLIKE, and OTHER. The ACV + CP candidates were rejected either for not meeting the score threshold or for being too red, a cut having been made on the colour for the best class selections. If added they would nearly double the best class sample. Extinction is not available to the classifier as a feature, nor was it used in the best class selection, so reddened sources are generally harder to classify, particularly if they are not well-represented in the training set. The SOLARLIKE classification is feasible given that it includes generic rotational variables as a subclass; more specific subclassifications (such as RS) would be desirable.

While Region D contains many classified LPVs, the unclassified sources are a mixture of ELL and OTHER. The ELL sources mostly have scores that are too low to be assigned a best class based on the classifier results alone, and must have been rejected by the SOS, though based on modelling-related cuts rather than the period as in Region B.

\subsection{Known issues}

The completeness of certain classes, even on their training sets, is notably poor even at lower score thresholds (Fig.~\ref{fig:training_xm_both}). These classes are typically characterised by small training samples or properties that are not well constrained by the feature set, or both. For example, due to performance considerations, the upper limit of frequencies used in period search was below the frequencies of most BLAPs; this makes them difficult for the classifier to classify confidently as the period from period search will be incorrect and the features derived from it largely unhelpful.

\begin{figure}
\centering
\includegraphics[width=\columnwidth]{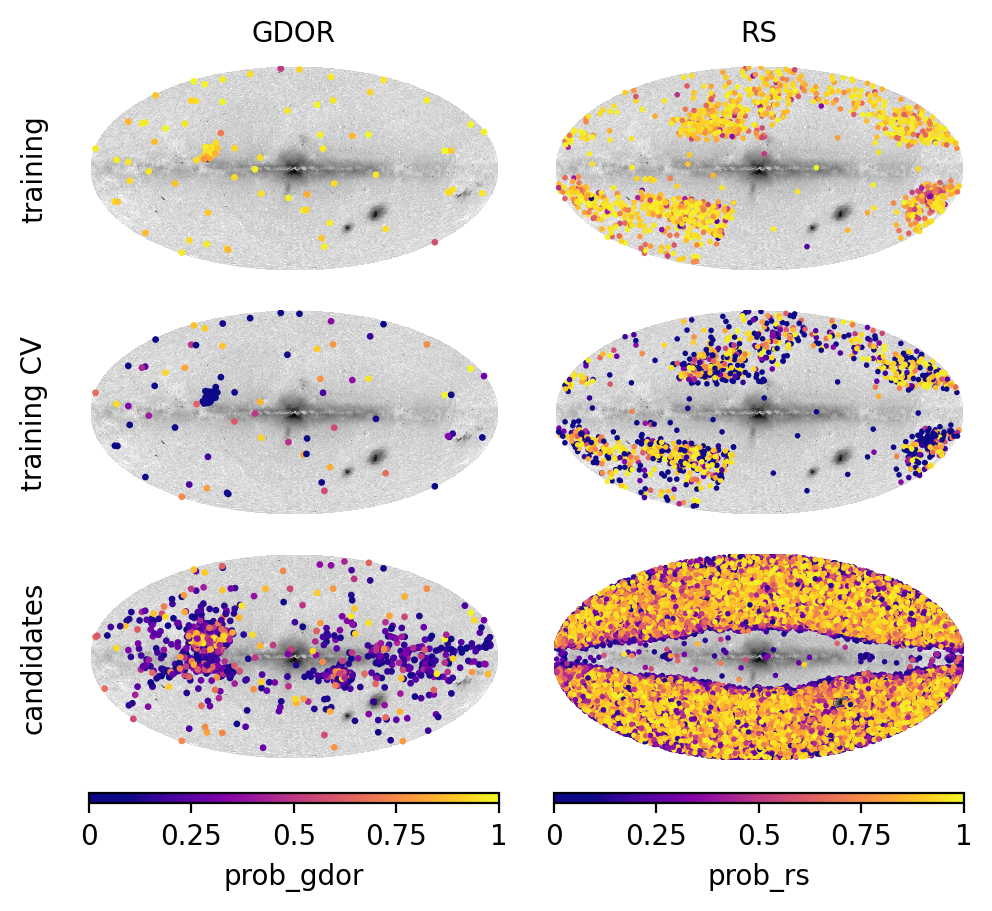}
\caption{Sky distribution in galactic coordinates of training sets and candidates for the problematic GDOR (left) and RS (right) classes. The top plots show the training set sources coloured by the scores of the final classifier. The middle plots show the same training sources coloured by cross-validation scores. The bottom plots shows all sources with scores greater than 0.1 (after cross-validation replacement). Sources in the scatter plots are partially ordered by score to emphasise highly scored sources. The grey backgrounds show the sky distribution of all training sources.}
\label{fig:gdor_rs_sky}
\end{figure}

In the cases of GDOR and RS, we see that not only is the completeness poor but that the highly scored sources exhibit unexpected and undesired sky location dependencies (Fig.~\ref{fig:gdor_rs_sky}). These indicate that the classifier has learned irrelevant features of the training set, a risk stemming from the large selection of features in conjunction with small training sets that do not adequately represent possible combinations of said features.

About one quarter of the GDOR training sources come from Kepler data (Table \ref{table:training_references}). The GDOR candidate sky distribution shows concentrations around the Kepler field and its antipode, suggesting that some aspect of the sky location (perhaps the scanning law) has been identified by the classifier as associated with this class. It is interesting to note that the cross-validation performance on this concentration of sources is low.

Much of the RS training set consisted of sources observed as part of the Catalina Sky Survey, a near-Earth object survey in the northern hemisphere that explicitly avoids the crowded regions of the galactic plane \citep{2014ApJS..213....9D}. The classifier in turn learned to use source density as a significant feature, which is unfortunately reflected in the final output.

Interestingly, many training sources in both classes ended up with SOLARLIKE as the highest scored class (e.g. Fig.~\ref{fig:dr4_confusion_percent}). SOLARLIKE is not incompatible with RS, as the variability is also caused by spots. The variability of the GDOR class comes from pulsation rather than rotation, but the class occupies a region in the period luminosity diagram that overlaps with bright rotators (e.g. Fig.~\ref{fig:classified_unclassified}).
Further investigation is required, ideally via retraining these classifiers with different, smaller feature sets that avoid leaking sky location, and more conservative negative class selection with reduced contamination.

\section{Output} \label{sect:output}

There are two DR4 tables in the \gaia Archive related to the supervised classification of variable sources described in this work.\footnote{The classifier and class definition tables that were present in DR3 have been dropped in favour of the documentation.} The first is \fieldName{vari_classifier_result}, which contains the classification results; the second table, new in DR4, is \fieldName{vari_classifier_feature}, containing a selection of features (Sect.~\ref{sect:features}).
More details of both published tables are provided in Sect.~15.4 of the DR4 documentation \citep{2026gdr4.reptE..15A} and in the detailed descriptions of the table fields in the \gaia Archive. A few key links between the results table contents and the discussions in this work are highlighted in this section. Some example queries are included in Appendix \ref{appendix:queries}.

The results table \fieldName{vari_classifier_result} has been expanded relative to DR3 both in the number of rows and number of columns. The growth in the length of table is due to the results being published for all candidate variable sources (not only those with a best class), as well as to the inclusion of multiple nominal classifiers, which means that a given source can be associated with multiple rows. The unique primary key is thus the \fieldName{source_id} and the \fieldName{classifier_name}. In practice only a single row per source is needed. 

The classifier name takes four values (compared to a single value in DR3): \texttt{Ovr}, \texttt{OvrCv}, \texttt{Multiclass}, and \texttt{MulticlassCv}. The latter two can be ignored unless the user is particularly interested in recreating the SOS module inputs (Appendix \ref{appendix:preliminary}), but follow the same logic described here, without an associated best class. The \texttt{Ovr} classifier corresponds to the results from the trained one-versus-rest classifiers (so it is a classifier in name only, in fact being 48 independent classifiers, and the scores will not sum to 1). The \texttt{OvrCv} classifier contains the cross-validation results (Sect.~\ref{sect:validation}), only for training sources (indicated by the newly added \fieldName{used_in_training} column). A user desiring unbiased, realistic scores for training sources can select the \texttt{OvrCv} classifier for those sources and the \texttt{Ovr} classifier for everything else. An example is given in Appendix \ref{appendix:queries}. Otherwise using only the \texttt{Ovr} classifier also ensures a unique score per source, albeit biased towards the training labels for training sources.

The best class (\fieldName{classifier_best_class_name}) and its score (\fieldName{classifier_best_class_prob}) are kept from DR3 with small adjustments to their names.
They are only filled for the \texttt{Ovr} and \texttt{OvrCv} classifiers, but not for all sources since a best class was not defined for every source. The best class name is unique per source; abbreviations match those used in this work, in \gaia DR3, and in the cross-match \citep{gavras2023xm}, with more details in the documentation. The associated score is taken from the row's classifier, so it will usually be different with the \texttt{OvrCv} classifier for training sources (and often lower). It always matches the value of the \fieldName{prob_*} column corresponding to the best class, described below. Since some source best classes are inherited from the SOS modules via the preliminary classification results, both scores can be lower than the usual threshold.

In addition to the classifier, best class, score, and training status, columns are used for the scores corresponding to each of the 48 scored classes. All of these \fieldName{prob_*} columns are filled for every result from the \fieldName{Ovr} and \fieldName{OvrCv} classifiers, and only a selection of columns for the preliminary multiclass one and its cross-validation counterpart. They represent the raw scores from the classifiers, with no additional adjustment or normalisation.

\section{Conclusions} \label{sect:conclusions}

The \gaia DR4 classification of variable sources has yielded an unprecedented output. The best class subsample includes millions of candidates not previously identified in literature.
Improvements in data and methodology have enabled most of the classified classes to have high completeness and purity while requiring minimal post-filtering compared to previous data releases. At the same time the publishing of the full results set alongside select variability features leaves the option to the user to further define their own cuts and selections.

Due to time constraints certain optimisations were left out of this data release, particularly around the classification of smaller classes and the separation of overlapping types. While large, the feature set does not always capture important distinctions between types, and does not leverage all data modalities, namely radial velocities and time series of low resolution spectral data. In some cases it is evident that the models have relied too much on less relevant features, at the expense of completeness. Though the calibration is reasonable within the training set, the class priors are certainly unrealistic, and the model does not degrade as gracefully as it could when confronted with little or noisy data. 

A promising avenue is that of unsupervised feature extraction, explored in DR4 by \citet{DR4-DPACP-298} but not used here. Such methods capture important aspects of the data with reduced dimensionality, enabling the use of fewer features and consequently simpler models which require less labelled data to train and are less prone to overfitting. Nonetheless the careful choice of training set and the understanding of the data remain essential. These latter points can be further augmented by techniques such as semi-supervised and active learning.

\begin{acknowledgements}
This work presents results from the European Space Agency (ESA) space mission {\it Gaia}. {\it Gaia} data are being processed by the {\it Gaia} Data Processing and Analysis Consortium (DPAC). Funding for the DPAC is provided by national institutions, in particular the institutions participating in the {\it Gaia} Multilateral Agreement (MLA). The {\it Gaia} mission website is \url{https://www.cosmos.esa.int/gaia}. The {\it Gaia} archive website is \url{https://archives.esac.esa.int/gaia}. The detailed list of acknowledgements for the {\it Gaia} mission and data processing can be found in \citet{DR4-DPACP-297} and at \url{https://gea.esac.esa.int/archive/documentation/GDR4/Miscellaneous/sec_acknowl}. Instructions for how to acknowledge the use of {\it Gaia} data are given at \url{https://www.cosmos.esa.int/web/gaia-users/credits}.
\end{acknowledgements}

\bibliographystyle{aa}
\bibliography{bib,dpac,dr4-papers,xm}

\begin{appendix}
\nolinenumbers

\section{Features} \label{appendix:features}

A set of 158 unique features was used for the models. Except for a few cases which are mentioned, all values are field-of-view (FoV) transit magnitudes (that is, not fluxes, and not individual CCD measurements). The feature set consisted of:

\begin{itemize}
  \item features based on colour (34):
  \begin{itemize}
    \item the first 10 coefficients of the mean BP and RP spectra, normalised to the median \gmag band magnitude; 
    \item broadband colours from all pairs of \gmag, \gbp, and \grp, using median values; 
    \item Synthetic colours from paired neighbouring SDSS (ugriz; 4 colours), JKC (UBVRI; 4 colours), and IPHAS (H$\alpha$\,ri; 2 colours) bands;
    \item Wesenheit \gmag calculated as \gmag  $-$  2 (\gbp $-$ \grp); 
  \end{itemize}
  \item whether the source is a primary or secondary source;
  \item amplitudes (21):
  \begin{itemize}
    \item log amplitudes in \gmag, \gbp, \grp, \gmag $-$ \grp, \gbp $-$ \grp at middle 90\%, 80\%, 50\% (the interquartile range), and 20\%;
    \item amplitude, defined as half the range in \gmag;
  \end{itemize}
  \item environment features (8):
  \begin{itemize}
    \item number density computed within 1\arcsec, 3\arcsec, 10\arcsec, 30\arcsec, and 100\arcsec\ radii; 
    \item median broadband colours (\gbp $-$ \gmag, \gbp $-$ \grp, \gmag $-$ \grp) computed within a 100\arcsec\ radius; 
  \end{itemize}
  \item source astrometry (14): 
  \begin{itemize}
    \item parallax, parallax error, and their ratio
    (not corrected for parallax zero-point); 
    \item total proper motion, its significance, and proper motion in declination (unintentional);
    \item Re-normalised Unit Weight Error (RUWE); 
    \item image parameter determination (IPD) goodness-of-fit harmonic amplitude; 
    \item absolute \gmag and Wesenheit \gmag magnitudes and their (possibly null) $\pm2\sigma$ bounds from parallax errors;
  \end{itemize}
  \item period search (28):
  \begin{itemize}
    \item $\log_{10}$ frequency, GLS amplitude in \gmag (normalised between 0 and 1), $\log_{10}$ false alarm probability (FAP), signal detection efficiency (SDE) in the full frequency range of period search $0.0004 - 25 \texttt{d}^{-1}$ and 3 sub ranges ($0.0004 - 0.1 \texttt{d}^{-1}$, $0.1 - 1 \texttt{d}^{-1}$, $1 - 0.1 \texttt{d}^{-1}$); 
    \item normalised GLS amplitude in \gmag, hybrid amplitude in \gmag, and $\log_{10}$ frequency of top peak of hybrid periodogram; 
    \item normalised GLS amplitude in \gbp and \grp for both the top GLS and hybrid frequencies;
    \item LK statistic of \gmag time series folded to dominant frequency from GLS; 
    \item LK statistic in \gmag, \gbp, \grp of the hybrid peak; 
    \item if LK statistic of \gmag time series folded to at half frequency better, ratio between that and original;
  \end{itemize}
  \item results of Fourier modelling in \gmag band with three harmonics at the dominant GLS frequency and half its value (22):
  \begin{itemize}
    \item amplitude $A_1$;
    \item amplitude ratios ($R_{21}$ and $R_{31}$) and phase offsets ($\Phi_{21}$ and $\Phi_{31}$) of the second and third harmonics;
    \item relative uncertainties of amplitudes $A_1$, $A_2$, and $A_3$;
    \item amplitudes $A_1$, $A_2$, and $A_3$ divided by the range;
  \end{itemize}
  \item correlations (4):
  \begin{itemize}
    \item Spearman correlations between \gmag and \gbp $-$ \grp, \gmag and \gmag $-$ \grp, and \gmag and the scan angle;
    \item Pearson correlation coefficient between \gbp and \grp;
  \end{itemize}
  \item the ratio of the standard deviations between the \gbp and \grp~bands;
  \item statistics based on the distribution of \gmag (25):
  \begin{itemize}
    \item the Abbe value;
    \item the unweighted 95\textsuperscript{th} percentile of magnitude changes per time interval between successive transits;
    \item the sample-size unbiased unweighted variance and kurtosis (central moments), denoised assuming Gaussian uncertainties
    \citep{rimoldini2014weightedskewness};
    \item the median;
    \item the ($\log_{10}$) median absolute deviation;
    \item the ($\log_{10}$) QSO and non-QSO variability parameters from \citet{butlerbloom2011quasars} adapted to the \gaia data;
    \item the ratio between the sample-size biased unweighted standard deviation and the root-mean-square of the uncertainties;
    \item $\log_{10}$ of the square root of the sample-size unbiased unweighted variance;
    \item the sample-size unbiased unweighted skewness moment, standardized by the measurement variance;
    \item the single-band Stetson variability index, pairing observations within 0.1 days;
    \item outlier median: the most outlying measurement $y_i$ with respect to the median and to its error $\sigma_{yi}$, that is ${\max(|y_i - med(y)| / \sigma_{yi})}$, as well as the trimmed version considering values between 5\textsuperscript{th} and 95\textsuperscript{th} percentiles; 
    \item percentile-based skewness $(P_{95} + P_{5} - 2 P_{50}) / (P_{95} + P_{5})$;
    \item features from \citet{richards2011variablestarsrf} (note that a few of these use fluxes): \fieldName{beyond1std}, \fieldName{flux_percentile_ratio_mid\{20,35,50,65,80\}}, \fieldName{median_buffer_range_percentage}, \fieldName{pair_slope_trend}, \fieldName{percent_amplitude}, \fieldName{percent_difference_flux_percentile}.
  \end{itemize}
\end{itemize}

\section{Training set} \label{appendix:training}

\begin{table*}
\caption[]{\label{table:training_references}Training set references.}
\begin{tabular}{lrll}
\hline \hline
Class name & Count & Subclasses & References \\
\hline
ACV & 987 &  & 1--6 \\
ACYG & 130 &  & 3, 6, 7 \\
AGN & 100682 & BLAZAR, QSO & 6, 8--15 \\
BCEP & 190 &  & 3, 6, 7, 16--22 \\
BE|GCAS & 1873 & BE, GCAS & 3, 6, 16, 23--27 \\
BLAP & 87 &  & 6, 28 \\
CEP & 16718 & ACEP, DCEP, RV, T2CEP & 2, 3, 6, 16, 20, 27, 29--39 \\
CP & 3213 & MCP, ROAM, ROAP & 4, 6, 16, 40--43 \\
CV & 3028 & AMCVN, UG & 6, 7, 27, 44--48 \\
DSCT|SXPHE & 30346 & DSCT, SXPHE & 2, 3, 6, 16, 20, 26, 27, 29, 31, 33, 35--37, 49--56 \\
ECL & 56018 & EA, EB, EW, PCEB & 2, 3, 6, 7, 16, 20, 26, 27, 29, 31, 33, 48, 49, 55, 57--63 \\
ELL & 28854 & HB & 3, 6, 7, 16, 20, 27, 29, 36, 41, 48, 64, 65 \\
EP & 311 &  & 6, 7, 66 \\
GALAXY & 100080 &  & 67 \\
GDOR & 92 &  & 6, 20, 51, 52, 68, 69 \\
L & 96295 &  & 3, 6, 27, 34 \\
LPV & 178577 & LSP, M, M|SR, OSARG, PPN, SARG & 2, 3, 6, 7, 16, 27, 29, 31, 33--36, 49, 57, 62, 70--77 \\
 &  & SR, SRA, SRB, SRC, SRD, SRS &  \\
MICROLENSING & 863 &  & 7, 78 \\
N & 10 &  & 6, 45 \\
RCB & 190 &  & 6, 7, 16, 27, 79, 80 \\
RR & 148988 & ARRD, RRAB, RRC, RRD & 2, 3, 6, 16, 20, 26, 27, 29--31, 33, 35--37, 49, 53, 81--90 \\
RS & 1261 &  & 3, 6, 7, 16, 29, 91 \\
S & 84218 &  & 6, 7, 62 \\
SDB & 779 & V1093HER, V361HYA & 6, 7, 27, 92 \\
SDOR & 20 &  & 6, 16, 27 \\
SN & 180 &  & 7, 45 \\
SOLARLIKE & 55266 & BY, ROT, SOLAR\_LIKE, UV & 3, 4, 6, 7, 16, 20, 26, 27, 29, 37, 55, 91, 93--102 \\
SPB & 670 &  & 3, 6, 7, 20, 21, 103, 104 \\
SXARI & 17 &  & 3, 6, 27 \\
SYST & 336 &  & 6, 7, 27, 34, 105--107 \\
WD & 332 & GWVIR, V777HER, ZZ, ZZA & 6, 7, 27, 108--111 \\
WR & 420 &  & 6, 27, 112, 113 \\
YSO & 12460 & CTTS, DIP, FUOR, GTTS, HAEBE & 6, 7, 26, 27, 62, 114--117 \\
 &  & IMTTS, TTS, UXOR, WTTS &  \\
ZZLEP & 9 &  & 6, 27 \\
\hline
\end{tabular}
\tablebib{
(1) \citet{2015A&A...581A.138B}; (2) \citet{2002AcA....52..397P}; (3) \citet{2021ApJS..254...42B}; (4) \citet{2019MNRAS.487.3523C}; (5) \citet{2024A&A...687A.211B}; (6) \citet{2006SASS...25...47W}; (7) \citet{DR3-DPACP-165}; (8) \citet{2017A&A...598A..17C}; (9) \citet{2020ApJ...892..105A}; (10) \citet{2020A&A...641A..62P}; (11) \citet{2015Ap&SS.357...75M}; (12) \citet{2023OJAp....6E..49F}; (13) \citet{2023ApJS..264....9Y}; (14) \citet{EDR3-DPACP-133}; (15) \citet{2020A&A...644A.159C}; (16) \citet{2012ApJS..203...32R}; (17) \citet{2005ApJS..158..193S}; (18) \citet{2009A&A...495..249M}; (19) \citet{2024ApJS..271...28S}; (20) \citet{2011A&A...529A..89D}; (21) P. De Cat (2016, priv. comm.); (22) \citet{2020AJ....160...32L}; (23) \citet{2002A&A...393..887M}; (24) \citet{2005MNRAS.361.1055S}; (25) \citet{2008A&A...478..659S}; (26) \citet{2025ApJS..276...57G}; (27) \citet{2023MNRAS.519.5271C,2018MNRAS.477.3145J,2019MNRAS.486.1907J,2019MNRAS.485..961J,2020MNRAS.491...13J,2021MNRAS.503..200J,ASASSN}; (28) \citet{2025AcA....75..223B}; (29) \citet{2014ApJS..213....9D}; (30) \citet{2020MNRAS.492.1061V}; (31) \citet{2014A&A...566A..43K}; (32) \citet{DR3-DPACP-169}; (33) \citet{2013AJ....146..101P}; (34) \citet{2004AJ....128.2965W}; (35) \citet{2013AcA....63..323P,2010AcA....60....1P,2010AcA....60..179P,2008AcA....58..163S,2008AcA....58..293S,2009AcA....59....1S,2009AcA....59..239S,2009AcA....59..335S,2010AcA....60...17S,2010AcA....60...91S,2010AcA....60..165S,2011AcA....61....1S,2011AcA....61..285S,2011AcA....61..217S,2013AcA....63...21S}; (36) \citet{2012AcA....62..219S}; (37) \citet{2016AcA....66..197H}; (38) \citet{2015AcA....65..233S}; (39) \citet{2017AcA....67..297S,2018AcA....68...89S,2020AcA....70..101S,2018AcA....68..315U}; (40) \citet{2009A&A...498..961R}; (41) \citet{2018MNRAS.480.2953G}; (42) \citet{2019MNRAS.488...18H}; (43) \citet{2012MNRAS.420..757W}; (44) \citet{2014MNRAS.441.1186D}; (45) \citet{Hodgkin2021}; (46) \citet{2003A&A...404..301R}; (47) \citet{2011AJ....142..181S}; (48) \citet{2016AcA....66..421P,2016AcA....66..405S}; (49) \citet{2009AcA....59...33P}; (50) \citet{2013A&A...550A.120S}; (51) \citet{2011A&A...534A.125U}; (52) \citet{2015AJ....149...68B}; (53) \citet{2012MNRAS.424.2528S}; (54) \citet{2010AJ....140..328G}; (55) \citet{2024A&A...688A..93H}; (56) \citet{2020AcA....70..241P,2021AcA....71..189S,soszynski2022ogledscuti,2023AcA....73..105S}; (57) \citet{2018AJ....156..241H}; (58) \citet{2023A&A...674A..16M}; (59) \citet{2016AJ....151...68K}; (60) \citet{2024MNRAS.533..324L}; (61) \citet{2008AJ....135..850D}; (62) \citet{2021RNAAS...5..282C}; (63) \citet{2022ApJS..258...16P}; (64) \citet{glowacki2024oglebinaries}; (65) \citet{2022ApJ...928..135W}; (66) \citet{2026Univ...12...62S}; (67) \citet{DR3-DPACP-101}; (68) \citet{2016MNRAS.458.2307K}; (69) \citet{2015ApJS..218...27V}; (70) \citet{2001A&A...369..178B}; (71) \citet{2007A&A...473..143D}; (72) \citet{2011A&A...536A..60S}; (73) \citet{DR3-DPACP-171}; (74) \citet{2019A&A...626A.112M}; (75) \citet{2004ApJS..154..623M}; (76) \citet{1997A&AS..122..463K}; (77) \citet{2022ApJS..260...46I}; (78) \citet{DR3-DPACP-166}; (79) \citet{2020A&A...635A..14T}; (80) \citet{2024PASP..136h4201K}; (81) \citet{2013ApJ...765..154D}; (82) \citet{2013ApJ...763...32D}; (83) \citet{DR3-DPACP-168}; (84) \citet{2006MNRAS.372.1657B}; (85) \citet{2002AJ....124..949P}; (86) \citet{2006AJ....132.1202K}; (87) \citet{2014MNRAS.441.1230A}; (88) \citet{2015MNRAS.446.2251T}; (89) \citet{2024A&A...689A.240Z}; (90) \citet{2014AcA....64..177S,2016AcA....66..131S,Soszynski-et-al-2019,2023AcA....73..105S}; (91) \citet{2008MNRAS.389.1722E}; (92) \citet{2024A&A...684A.118U}; (93) \citet{2010A&A...520A..15M}; (94) \citet{2013A&A...555A..63D}; (95) \citet{2007A&A...469..713M}; (96) \citet{2010A&A...520A..79M}; (97) \citet{DR3-DPACP-173}; (98) \citet{2010MNRAS.408..475H}; (99) \citet{2016ApJ...831...27H}; (100) \citet{2015A&A...583A..65R}; (101) \citet{2017ApJ...835...61Z}; (102) \citet{2019MNRAS.487.4695S}; (103) \citet{2003A&A...404..689N}; (104) \citet{2023ApJS..268...16S}; (105) \citet{2019ApJS..240...21A}; (106) \citet{2026MNRAS.546ag125M,2026ApJS..285...45M}; (107) \citet{2000A&AS..146..407B}; (108) \citet{2022MNRAS.511.1574R}; (109) \citet{2017ASPC..509....3D}; (110) \citet{2019MNRAS.486.4574R}; (111) \citet{2019A&ARv..27....7C}; (112) \citet{2012A&A...547A..83G}; (113) \citet{2025A&A...695A.227M}; (114) \citet{2020MNRAS.496.3257B}; (115) \citet{2020IAUS..345..378V}; (116) \citet{2018AJ....156...71C}; (117) \citet{2025A&A...702A..63R}.
}
\end{table*}

The literature references used to define the training set are listed in Table \ref{table:training_references}, following the abbreviations defined in \citet{gavras2023xm}. For compactness, subclasses are not split into separate rows, even if they are classified separately.

The training labels for the sources in the training set (that is, the positive and negative examples used to train each class) are available via FTP.\footnote{\url{https://www.cosmos.esa.int/web/gaia/dr4-training-set-for-supervised-classification-of-variable-sources}}

\section{Preliminary models} \label{appendix:preliminary}

During the processing several intermediate models were trained and employed. Certain of these models were used in the final variability output, due to time constraints and a desire to maintain stability for downstream dependencies. These were a preliminary classifier targeted at eclipsing binaries, and a multiclass model with several classes corresponding to SOS inputs. We discuss them here briefly but do not apply the analysis from the rest of the paper. Both used preliminary versions of the training set, with less stringent filtering and not all catalogues having been cross-matched using the DR4 data. Additional features were also included, notably the time series duration and observation count, which were dropped to avoid certain biases in the final classifiers.

The eclipsing binaries SOS \citep{DR4-DPACP-264} relied on a three-class classifier that separated eclipsing binaries and ellipsoidal modulation from other types.
The scores are not published in the classification tables, but rather in \fieldName{vari_eclipsing_binary.classification_score}, though only for sources in the eclipsing binaries SOS.

A multiclass classifier was also used for the penultimate run, and kept in the final run to preserve the inputs into the dependent SOS modules. It is published for traceability in the \fieldName{vari_classifier_result} table along with its cross-validation version as the \texttt{Multiclass} and \texttt{MulticlassCv} classifiers respectively. The class grouping was different compared to the final classifiers, so only the classes that were used as SOS inputs are published (CEP, ELL, EP, LPV, MICROLENSING, RR), and only for sources with a score meeting the threshold for at least one of those modules. The pre-main-sequence SOS \citep{DR4-DPACP-276} took input from the DSCT|GDOR|SXPHE and YSO classes of this classifier, but these scores are not published, as the former class was split into DSCT|SXPHE and GDOR, and the multiclass output for YSO was found to be biased by sky position and was not used by the YSO SOS.

\section{Score adjustment} \label{appendix:adjustment}

The scores are published exactly as they come from the classifiers. In this section we consider a few ways in which the scores can be modified to make them more consistent or realistic.

\subsection{Normalisation} \label{appendix:normalisation}

As mentioned in the introduction of Sect.~\ref{sect:models}, the scores of the different classes are not normalised; that is, they do not sum to 1. Of course it is easy to force this. However, to properly weight the certainties of the different scores, the normalisation should be done using odds rather than by summing the scores. Otherwise the distinction is lost between scores very close to 1.

The class scores $p_i$ are first converted to log-odds, or logits:
\begin{equation} \label{eq:logodds}
    z_i = \ln \frac{p_i}{1 - p_i}.
\end{equation}
They are then combined using a softmax function:
\begin{equation} \label{eq:softmax}
    p^\prime_i = \frac{e^{z_i}}{\sum_{j=1}^{n} e^{z_j}}.
\end{equation}
The exponentiation and natural log cancel each other out, so this is simply a normalisation in the space of odds. However the logit formulation in Eq.~\ref{eq:logodds} is useful for other transformations.

An important consideration is the composition of denominator of Eq.~\ref{eq:softmax}. Ideally the classes in the denominator form a partition of the space of all possible classes; that is they are disjoint and their union includes all variability types. Among the published classes, one such partition would be the 36 classes considered in the best class selection, with the addition of OTHER and the removal of BLAZAR, HB, L, and S, which can all overlap with other classes.

Any time scores for multiple classes are considered, for example to select a clean set of candidates, the recommended approach is to first normalise the scores as described here and then cut on the normalised score of the class of interest. This method should be better than cuts on the scores of the undesired classes, for example the cuts on the OTHER scores that were used in the best class selection for some classes and described in Sect.~\ref{sect:othersources}.

\subsection{Calibration} \label{appendix:calibration}

\begin{figure}
\includegraphics[width=\columnwidth]{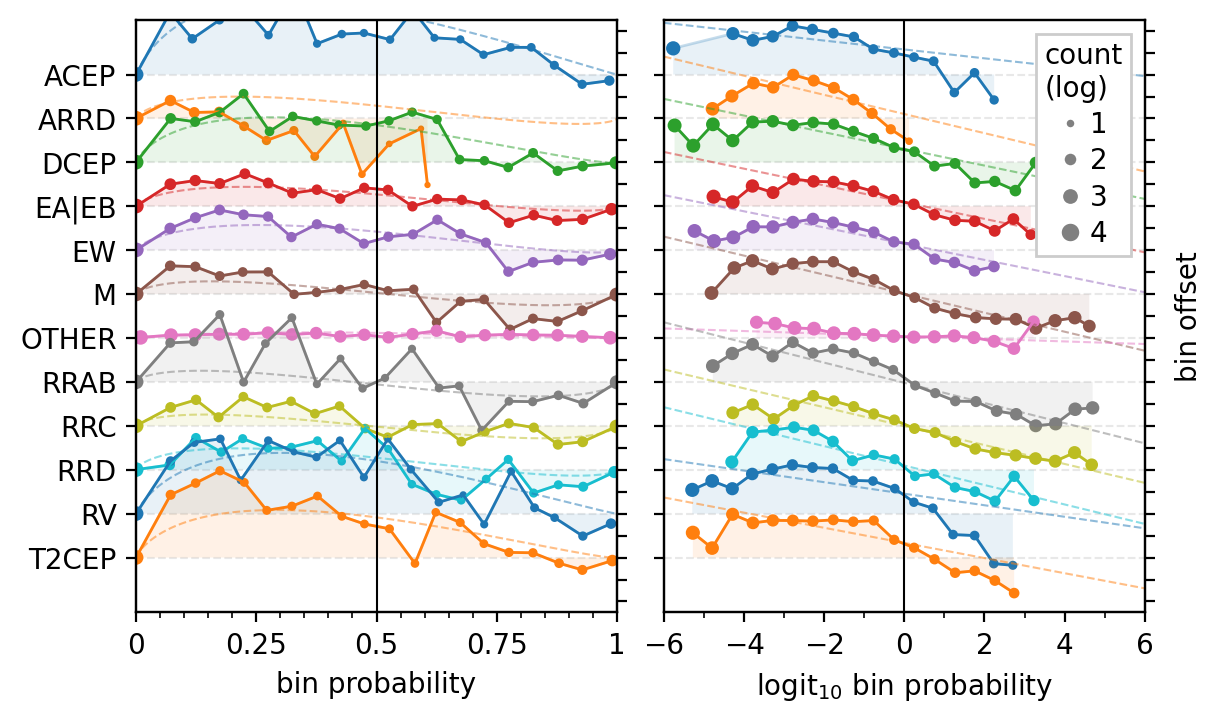}
\caption{Same as Fig.~\ref{fig:reliability_diagram}, for classes not shown in that figure. The best-fit logistic regression curves are additionally shown as coloured dashed lines for illustration.}
\label{fig:reliability_diagram_extra}
\end{figure}

The problem of calibration was discussed in Sect.~\ref{sect:calibration}. The reliability diagrams for classes not shown in Fig.~\ref{fig:reliability_diagram} (that is, those not considered for the best class selection) are shown in Fig.~\ref{fig:reliability_diagram_extra}. It is interesting that the OTHER class is extremely well calibrated.

One method of calibration is Platt scaling \citep{platt2000scaling}. It relies on logistic regression to transform scores from a model into better-calibrated probabilities, and involves finding the coefficients $a$ and $b$ to the function:
\begin{equation} \label{eq:platt}
    p^\prime = \frac{1}{1 + e^{-(a \ln(p / (1 - p)) + b)}}
\end{equation}
that maximise the likelihood. Here $p^\prime$ is the calibrated probability, and $p$ is the original value. This is a linear function in the logit space:
\begin{equation} \label{eq:platt_logit}
    z^\prime = a z + b,
\end{equation}
that is, in the right hand plots of Figs.~\ref{fig:reliability_diagram} and Fig.~\ref{fig:reliability_diagram_extra}.

We fitted coefficients for all classes using the cross-validation results. Examples are shown in Fig.~\ref{fig:reliability_diagram_extra}, and the fitted coefficients are listed in Table \ref{table:platt_coefficients}. The coefficients can be plugged directly into Eq.~\ref{eq:platt} to adjust the scores.

\begin{figure}
\includegraphics[width=\columnwidth]{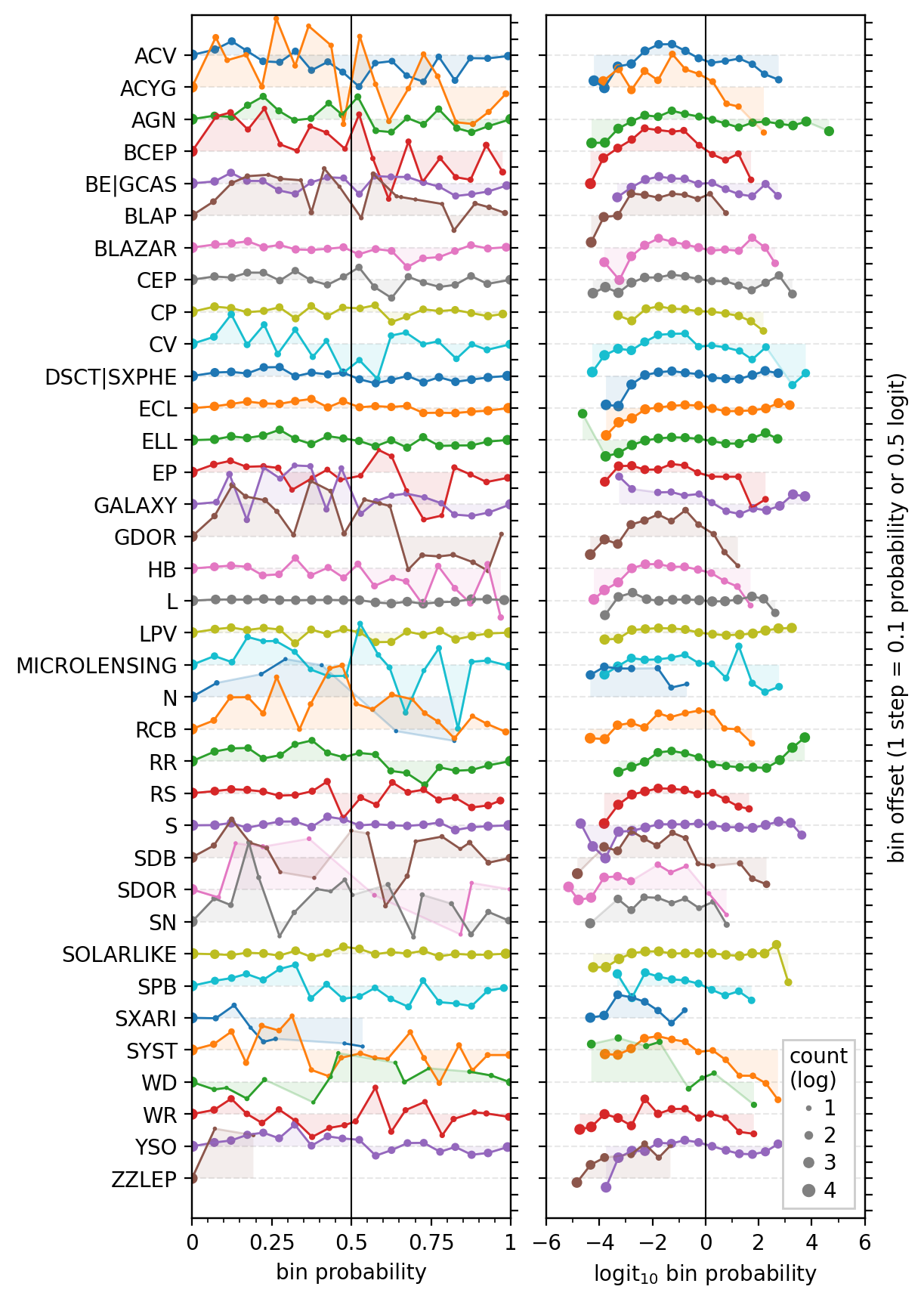}
\caption{Same as Fig.~\ref{fig:reliability_diagram}, after adjusting the scores using the best-fit logistic regression coefficients from Platt scaling.}
\label{fig:reliability_diagram_sub}
\end{figure}

\begin{figure}
\includegraphics[width=\columnwidth]{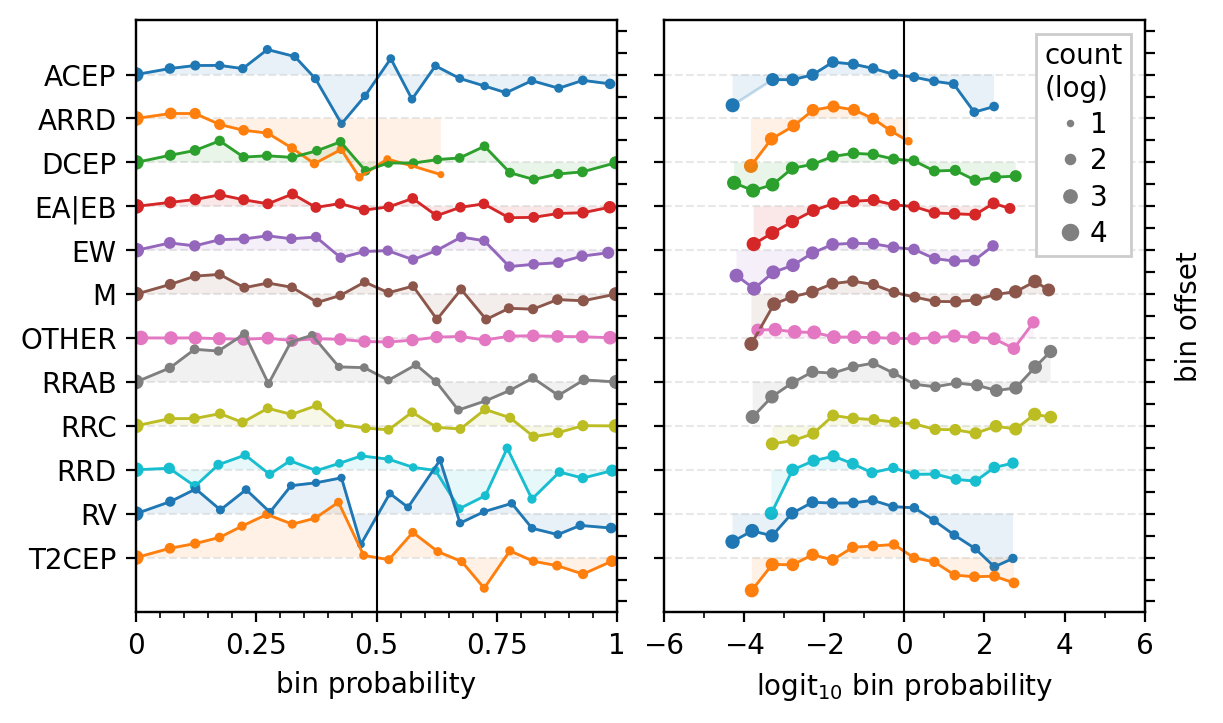}
\caption{Same as Fig.~\ref{fig:reliability_diagram_sub}, for classes not shown in that figure.}
\label{fig:reliability_diagram_extra_sub}
\end{figure}

By construction, this improves calibration everywhere (Figs.~\ref{fig:reliability_diagram_sub} and \ref{fig:reliability_diagram_extra_sub}) but the smaller classes especially still show deviations. A more flexible method such as isotonic regression could be used but this has a higher risk of overfitting, and the utility is anyway limited by the set on which the calibration is computed.

\begin{table}
\caption{\label{table:platt_coefficients}Fitted Platt scaling coefficients for each class. The class names DSCT|SXPHE, MICROLENSING, and SOLARLIKE are truncated for width. }
\centering
\begin{tabular}{lrr|lrr}
\hline\hline
Class & $a$ & $b$ & Class & $a$ & $b$ \\
\hline
ACEP & 0.899 & 1.317 & M & 0.783 & 0.023 \\
ACV & 0.834 & 0.73 & MICRO\ldots & 0.808 & 1.002 \\
ACYG & 0.802 & -0.036 & N & 0.887 & -0.054 \\
AGN & 0.745 & 0.311 & OTHER & 0.97 & 0.093 \\
ARRD & 0.782 & 0.234 & RCB & 0.772 & 0.008 \\
BCEP & 0.784 & -0.046 & RR & 0.76 & 0.078 \\
BE|GCAS & 0.793 & 0.385 & RRAB & 0.77 & -0.046 \\
BLAP & 0.78 & -0.023 & RRC & 0.785 & -0.016 \\
BLAZAR & 0.786 & 0.21 & RRD & 0.779 & 0.219 \\
CEP & 0.872 & 0.945 & RS & 0.829 & 0.344 \\
CP & 0.792 & 0.381 & RV & 0.869 & 1.046 \\
CV & 0.838 & 0.979 & S & 0.853 & 0.122 \\
DCEP & 0.81 & 0.706 & SDB & 0.826 & -0.055 \\
DSCT|\ldots & 0.822 & 0.212 & SDOR & 0.85 & -0.053 \\
EA|EB & 0.809 & 0.218 & SN & 0.829 & 0 \\
ECL & 0.836 & 0.166 & SOLAR\ldots & 0.883 & 0.177 \\
ELL & 0.826 & 0.292 & SPB & 0.764 & 0.284 \\
EP & 0.916 & 1.553 & SXARI & 0.791 & -0.051 \\
EW & 0.816 & 0.341 & SYST & 0.936 & 1.618 \\
GALAXY & 0.815 & -0.54 & T2CEP & 0.827 & 0.767 \\
GDOR & 0.794 & -0.035 & WD & 0.997 & -0.072 \\
HB & 0.882 & 0.767 & WR & 1.016 & 2.298 \\
L & 0.968 & 0.023 & YSO & 0.816 & 0.45 \\
LPV & 0.836 & -0.029 & ZZLEP & 0.882 & -0.051 \\
\hline
\end{tabular}
\end{table}

\subsection{Priors} \label{appendix:priors}

The class priors should also be considered as well. They are implicitly defined by the training set composition and the model performance \citep{bailerjones2008quasarclassification}. The priors can be naturally adjusted in the logit space, by adding the natural logarithm of the ratio between the new prior $\pi$ and the original $\pi_0$, as
\begin{equation} \label{eq:logoddsprior}
    z_i = \ln \frac{p_i}{1 - p_i} + \ln \frac{\pi}{\pi_0},
\end{equation}
and then recombining via softmax, again considering the class composition of the denominator. This is equivalent to multiplying the scores themselves by the ratios of the priors and then renormalising. Some discussion of this and other approaches can be found in \citet{vsipka2022hitchhiker}.

\section{Subtypes compared to SOS results}

In addition to the 37 classes comprising the majority of the analysis (the 36 classes considered for the "best" class plus OTHER), the supervised classification provides sub-classifications for Cepheids (4 types), eclipsing binaries (2 types), long period variables (1 type, Miras), and RR Lyrae (4 types). The sub-classifications are also performed explicitly by the Cepheid and RR Lyrae SOS modules for their respective classes, allowing them to be compared directly. For eclipsing binaries, the groupings of the fitted model parameters offer a point of comparison. Miras are not treated explicitly by the LPV SOS. In all cases the classification results rely on a more generic analysis than that of the SOS modules, and thus should be treated with caution.

\begin{figure}
\centering
\includegraphics[width=\hsize]{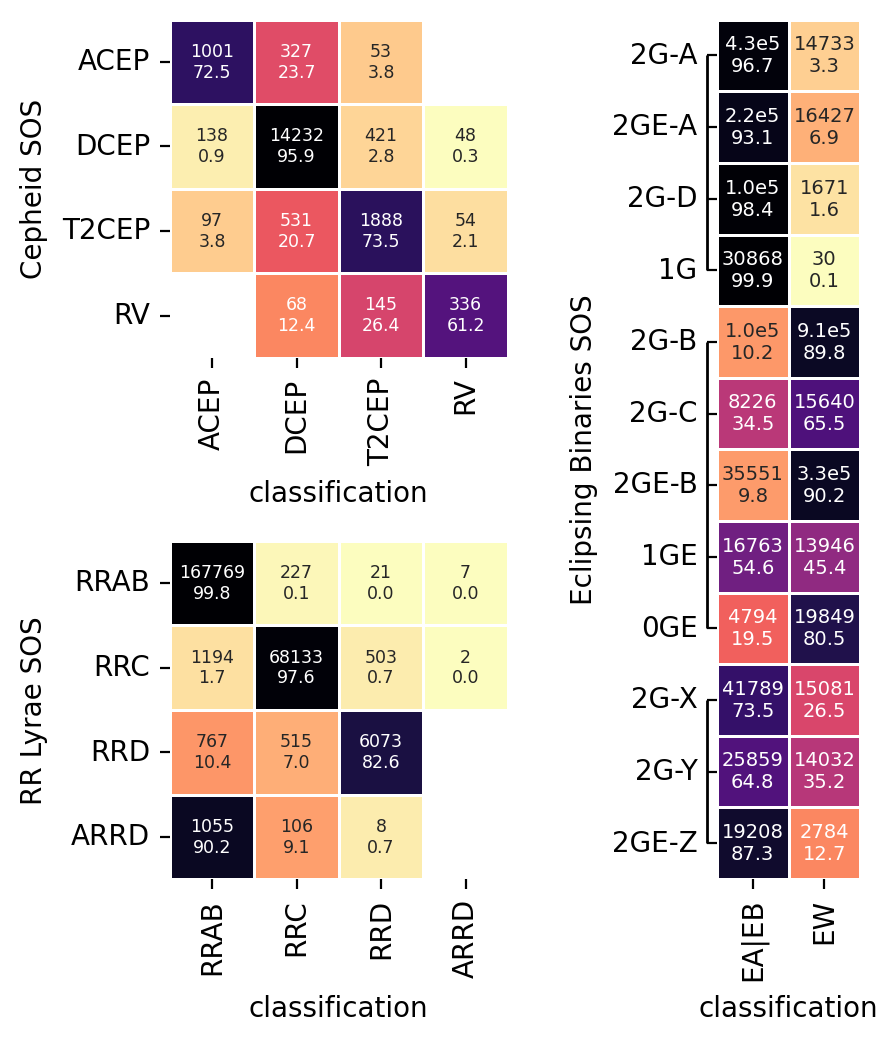}
\caption{Confusion matrix between subtypes of Cepheids, RR Lyrae, and eclipsing binaries from the SOS modules and the highest scored subclass from classification. The numbers in each cell represent the count and the row-sum-normalised percentage. Cells are coloured by the latter.}
\label{fig:sos_cep_rr_ecl_confusion}
\end{figure}

Fig.~\ref{fig:sos_cep_rr_ecl_confusion} shows the confusion between the Cepheid, RR Lyrae, and Eclipsing Binary SOS module subtype classifications and those coming from supervised classification. The classification class is simply taken as the highest scored subtype.

The Cepheid sub-classifications depend on absolute magnitudes, with different period-luminosity relations traced by classical (DCEP), anomalous (ACEP) and Type II (T2CEP and RV) Cepheids. In some cases the SOS will also use membership in structures at known distances (primarily the Magellanic clouds), which are not considered by classification. However the confusion between RV and T2CEP is surprising given that the photometric period is the determining factor, and that the vast majority of the SOS periods match the most significant peak from the periodogram used by classification. We trace this discrepancy to the training set. Within literature, RV stars exhibit photometric periods as little as 20 days (time between local minima, which differ in depth; the actual period is double), while the SOS module appears to set the threshold at around 25 days. This is not the main issue unfortunately; we also see many objects with periods longer than 25 days labelled as T2CEP in the training set \citep[stemming from the cross match;][Fig.~15]{gavras2023xm}, which likely led to the mixing of RV stars with other T2CEP in the classifier results.

The RR Lyrae sub-classifications do not suffer from the same problems, in part because the training set labels were derived from the SOS module sub-classifications. However, since there are no features for multiple periods, the classification of the relatively rarer RRD and ARRD types is not as consistent with the SOS as those of RRAB and RRC.

The eclipsing binary sub-classifications refer to different regions of the model parameter space and do not directly match those of classification, we can associate them following \citet{2023A&A...674A..16M}: 2G-A, 2GE-A, 2G-D, and 1G are wide, detatched or semi-detached systems corresponding to the EA|EB type, while 2G-B, 2G-C, 2GE-B, 1GE, and 0GE are tight, contact systems. The remaining types 2G-X, 2G-Y, and 2GE-Z do not fit neatly into the aforementioned groupings. We see high agreement for the wide systems, and good agreement for the tight ones, at least for the largest categories of SOS models.

\begin{figure}
\centering
\includegraphics[width=\hsize]{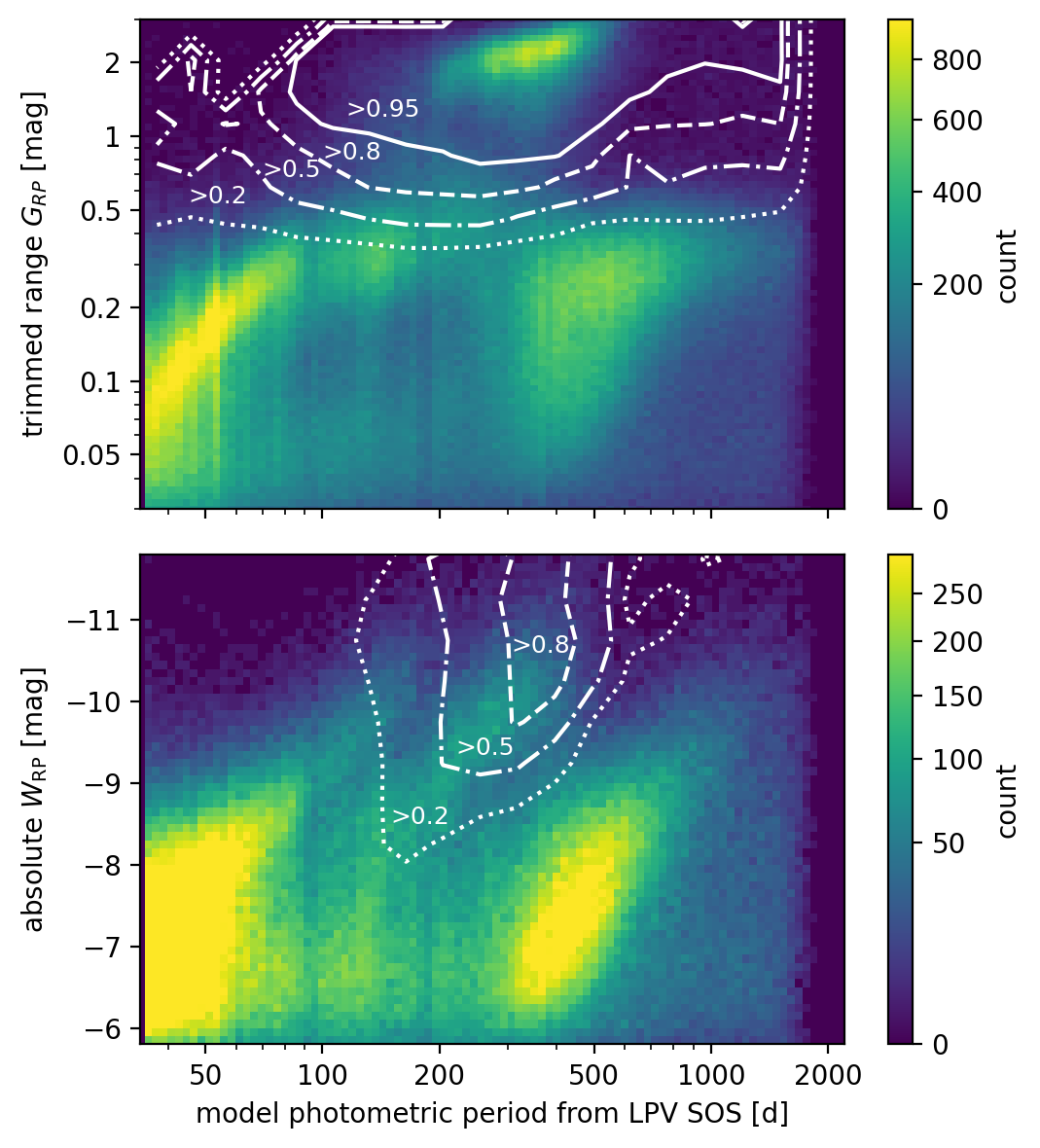}
\caption{Trimmed \grp ranges and absolute Wesenheit \grp magnitudes of periodic sources from the LPV SOS, versus the primary photometric period. The white contours show the average relative Mira probabilities from classification.}
\label{fig:mira_amplitudes_luminosity}
\end{figure}

While the LPV SOS \citep{DR4-DPACP-254} does not perform subclass classification, we can consider the period amplitude and period luminosity diagrams, taking the period derived from the SOS module (Fig.~\ref{fig:mira_amplitudes_luminosity}). For the amplitude we use the trimmed range in \grp, following \citet{DR4-DPACP-277}. The Wesenheit index for absolute magnitude is taken as \grp $-$ 1.3 (\gbp $-$ \grp), with the selection limited to sources with relative parallax errors better than 20\%. The average Mira probability (taken as \fieldName{prob_m} / \fieldName{prob_lpv}, clipped between 0 and 1, for all LPV sources within each bin) is strongly correlated with the range. The highest average probability also lies within the correct sequence in the period-luminosity diagram.

\section{Sample ADQL queries} \label{appendix:queries}

This section contains a few examples of queries to access and manipulate the data from this work in the \gaia Archive.

Users interested in a unique best class per source should avoid duplicate entries by restricting to the \texttt{Ovr} classifier.

\begin{lstlisting}[caption={Counts of best classes.}]
SELECT
  classifier_best_class_name,
  COUNT(*)
FROM gaiadr4.vari_classifier_result
WHERE classifier_name='Ovr'
GROUP BY 1
ORDER BY 1
\end{lstlisting}

Retrieving candidates from a given class also restricts to the one-versus-rest; here it is shown how to merge the cross-validation scores in order to have unbiased results for training sources. The use of the \texttt{TOP} selection alongside \texttt{ORDER BY} is best accompanied by a basic filter on the classifier score to avoid sorting the entire table.

\begin{lstlisting}[caption={Top 1000 RR Lyrae candidates by classifier score.}]
SELECT TOP 1000 source_id, prob_rr
FROM gaiadr4.vari_classifier_result
WHERE
(
  classifier_name='OvrCv'
  OR (
    classifier_name='Ovr'
    AND used_in_training='false'
  )
)
AND prob_rr > 0.5
ORDER BY prob_rr DESC
\end{lstlisting}


This next query demonstrates how to extract the highest scored subtype from classification using the ADQL functions \texttt{ESDC\_GREATEST} and \texttt{ESDC\_CASE\_CONDITION}. The set of classes could be expanded, for example to query the highest scored classification class for a given source among any desired set of classes. 

\begin{lstlisting}[caption={Comparison of Cepheid subtypes between supervised classification and SOS tables.}]
SELECT
ESDC_CASE_CONDITION(
  '',
  prob_acep=max_prob, 'ACEP',
  prob_dcep=max_prob, 'DCEP',
  prob_t2cep=max_prob, 'T2CEP',
  prob_rv=max_prob, 'RV'
) AS classif_cls,
sos_cls,
COUNT(*) AS cnt
FROM (
  SELECT
  prob_acep, prob_dcep,
  prob_t2cep, prob_rv,
  ESDC_GREATEST(
     prob_acep, prob_dcep,
     prob_t2cep, prob_rv
  ) AS max_prob,
  ESDC_CASE_CONDITION(
    type_best_classification,
    type2_best_sub_classification='RV_TAU',
    'RV'
  ) AS sos_cls
  FROM user_dr4rc3.vari_classifier_result
  JOIN user_dr4rc3.vari_cepheid
  USING(source_id)
  WHERE (
    classifier_name='OvrCv'
    OR (
      classifier_name='Ovr'
      AND used_in_training='False'
    )
  )
) AS cepheids
GROUP BY 1, 2
ORDER BY 1, 2
\end{lstlisting}

\section{Additional figures}

\begin{figure}
\centering
\includegraphics[width=\columnwidth]{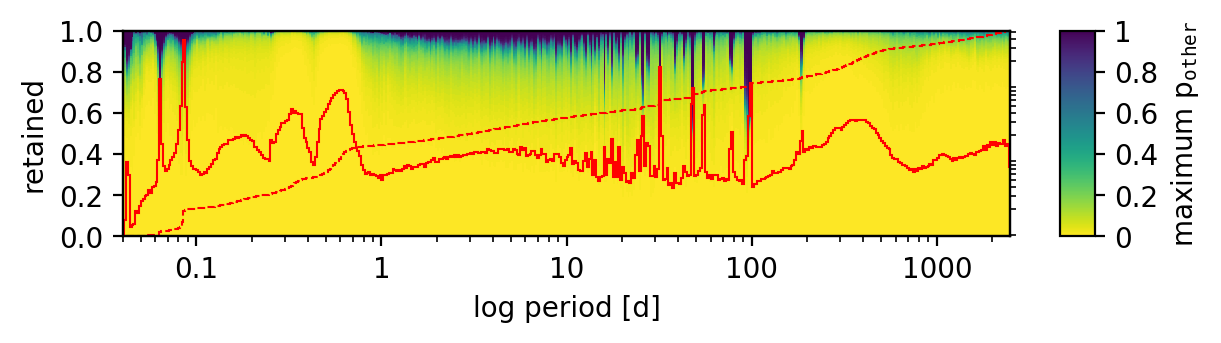}
\caption{Same as the bottom subplot of Fig.~\ref{fig:period_p_other}, for training sources with FAP less than 0.01 and not labelled OTHER. The solid red line shows the log-scaled period distribution of these training sources, and the dashed line the linear cumulative distribution.}
\label{fig:period_p_other_training}
\end{figure}

Fig.~\ref{fig:period_p_other_training} shows the period distribution of training sources not labelled OTHER, with the recovery in each period bin versus \fieldName{prob_other}. Known astrophysical variables are kept at a much higher rate across the entire distribution, compared to the full selection of candidate variables shown in Fig.~\ref{fig:period_p_other}. Note that these are observed periods in \gaia time series (rather than literature periods), so the relevant comparison is the histogram on the right side of Fig.~\ref{fig:period_search}.

\begin{figure*}
\centering
\includegraphics[width=\hsize]{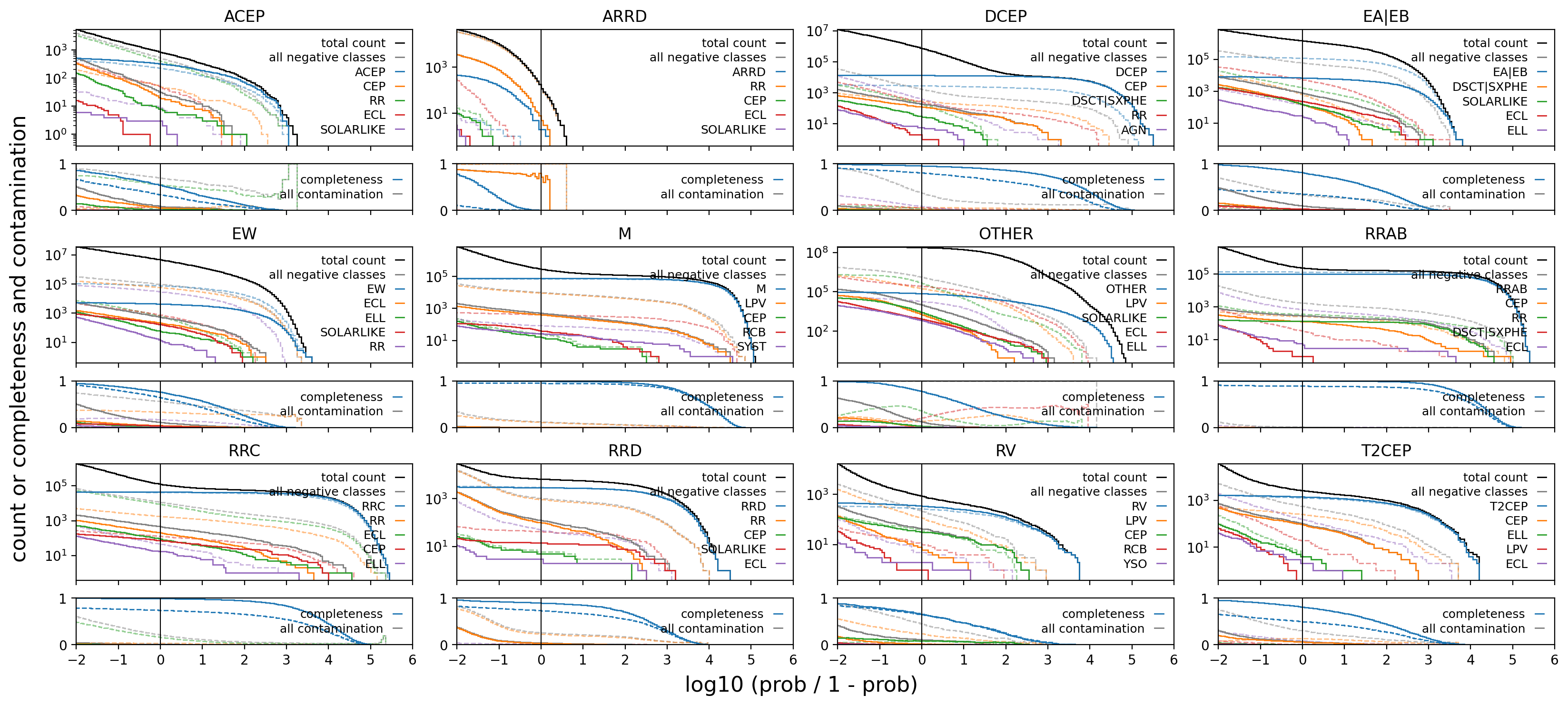}
\caption{Same as Fig.~\ref{fig:training_xm_both}, for classes not considered for best class selection. When the superclass is listed as a contaminant, only incompatible subclasses of that superclass are included.}
\label{fig:training_xm_both_extra}
\end{figure*}

Fig.~\ref{fig:training_xm_both_extra} shows the counts and completeness and contamination estimates for the remaining classes not shown in Fig.~\ref{fig:training_xm_both}.

\begin{figure*}
\centering
\includegraphics[width=\hsize]{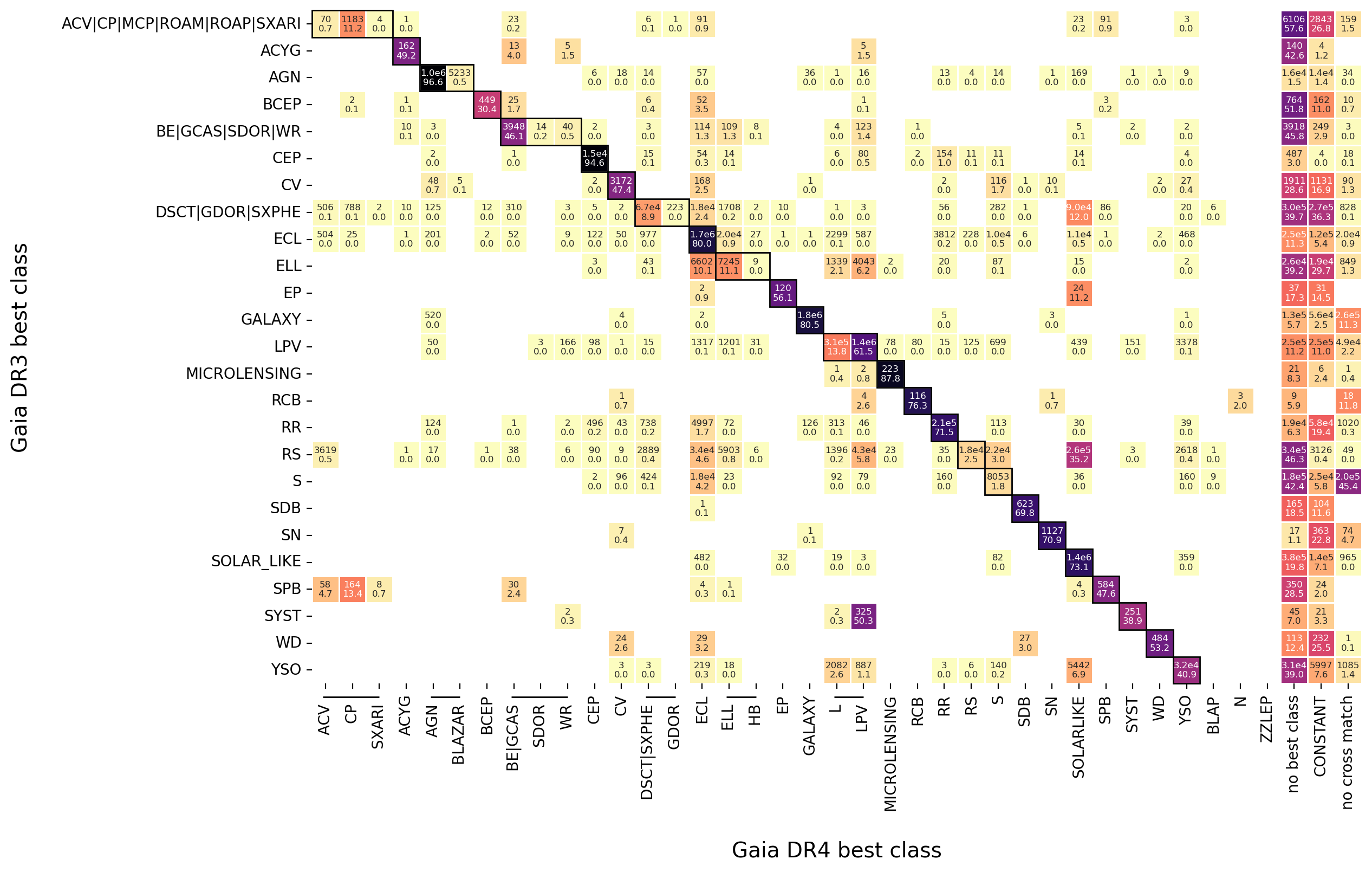}
\caption{Confusion matrix between \gaia DR3 best classes and those determined in this work. \gaia DR4 classes are ordered according to their grouping from DR3 for legibility. Columns corresponding to new classes in DR4, as well to sources that were either not assigned a best class, not detected as variable, or not successfully cross-matched are on the right. The numbers in each cell represent the count and the row-sum-normalised percentage. Cells are coloured by the latter.}
\label{fig:gdr3_dr4_confusion}
\end{figure*}

Fig.~\ref{fig:gdr3_dr4_confusion} shows the fates of the classified sources from DR3 in terms of their best classes or lack thereof in DR4. Some sources were not detected as variable or not cross-matched at all. Numbers from DR4 can be compared to the totals in Fig.~\ref{fig:class_counts}.

The usual cross match approach based on position and magnitude missed many sources, most notably for the CV, GALAXY, RCB, and SN classes, possibly because their mean magnitudes changed too significantly. However for many of these cases, a source with the same identifier can be found in DR4. For Fig.~\ref{fig:gdr3_dr4_confusion}, those sources were used to expand the cross match set when no match was found using the usual approach. Because the source identifiers change between releases, there is still a risk of confusion. Nonetheless many of the sources matched in this manner have the same class in DR3 and DR4, or are at least variable. It should be noted that a similar comparison based only on the source identifiers will give different results in some cases.

\begin{figure*}
\centering
\includegraphics[width=\hsize]{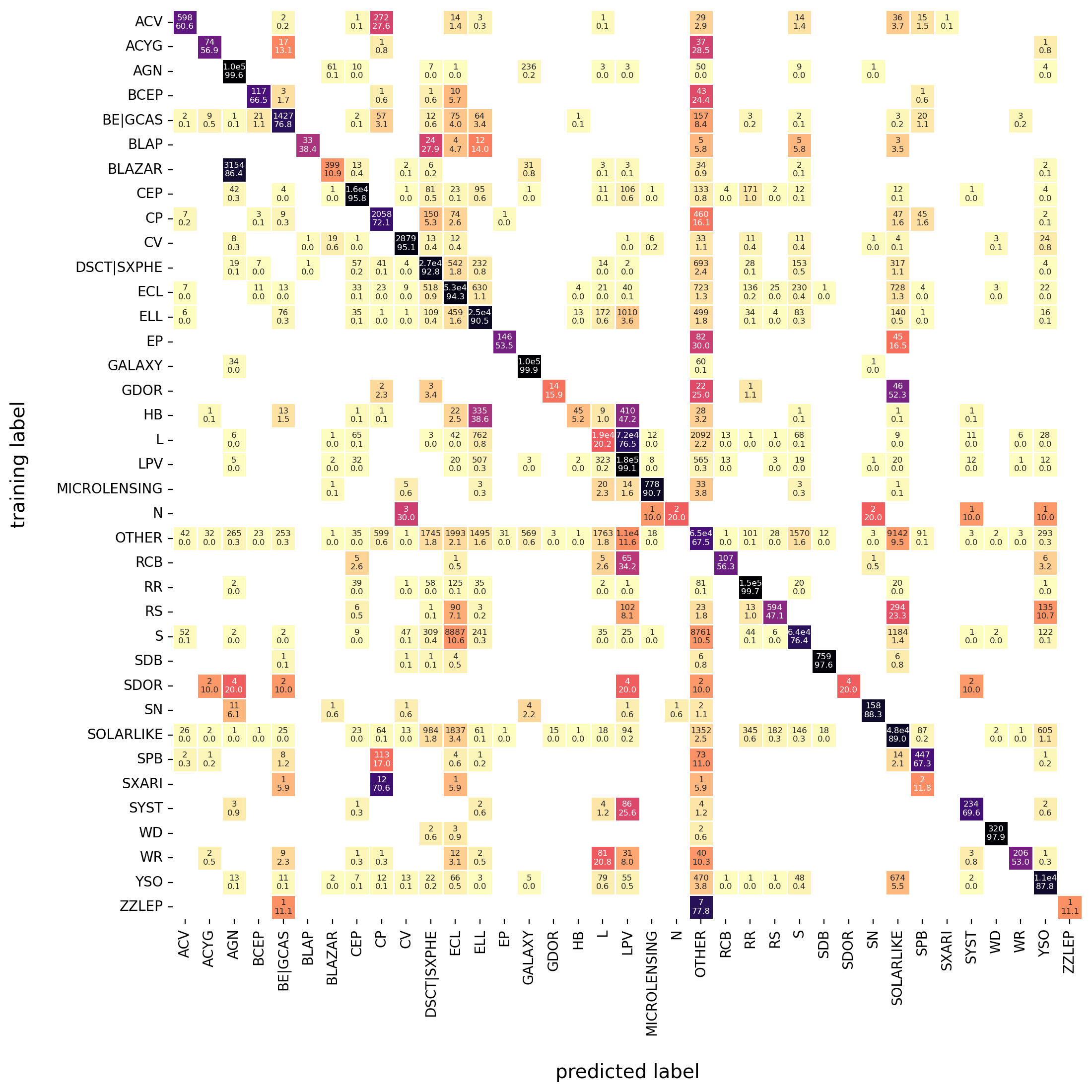}
\caption{Confusion matrix for training sets. Each row represents the highest scoring class (or classifier) for the sources with a given training label. Because training sets were different for each class, the selection and number of sources in each row is different. The numbers in each cell represent the count and the row-sum-normalised percentage. Cells are coloured by the latter.}
\label{fig:dr4_confusion_percent}
\end{figure*}

Fig.~\ref{fig:dr4_confusion_percent} shows a simple confusion matrix for the DR4 classifiers, taking the highest scored class for each training source of each type, based on the cross-validation results. This is an overly simplistic view, as, for example, different classifiers have different implicit priors due to their selections of training instances, which affect their relative scores, and no threshold is applied on the confidences. Some sources are also compatible with multiple labels, such as BLAZAR and AGN or HB and ELL.

\end{appendix}
\end{document}